\documentclass[utf8]{frontiersinFPHY_FAMS}
\onecolumn
\def\keyFont{\fontsize{8}{11}\helveticabold }
\DeclareMathSizes{11}{11}{8}{6}
\usepackage{lineno}
\usepackage{booktabs}
\usepackage{url}
\newcommand{\dtrue}{\Delta_{\mathrm{true}}}
\newcommand{\dpred}{\Delta_{\mathrm{pred}}}
\newcommand{\derr}{\Delta_{\mathrm{err}}}

\def\firstAuthorLast{Cleeve {et~al.}}
\def\Authors{J. Cleeve\,$^{1,*}$, S. Chung,$^{1}$, S. Tandon,$^{1}$, and G. Karagiorgi$^{1}$}
\def\Address{$^{1}$Columbia University, New York, NY, USA}
\def\corrAuthor{J. Cleeve}
\def\corrEmail{jhc2191@columbia.edu}

\makeatletter
\def\ps@preprint{%
  \def\@oddhead{\vbox{\hbox to\textwidth{\small\sffamily\bfseries\itshape\firstAuthorLast\hfil}\vskip 4pt\hrule}}%
  \let\@evenhead\@oddhead
  \def\@oddfoot{\hfil\small\sffamily\bfseries\thepage}%
  \let\@evenfoot\@oddfoot}
\def\ps@preprintfirst{%
  \let\@oddhead\@empty \let\@evenhead\@empty
  \def\@oddfoot{\hfil\small\sffamily\bfseries\thepage}%
  \let\@evenfoot\@oddfoot}
\makeatother

\begin{document}

\title{Self-Supervised Learning for Mapping of Space-charge Distortions in Liquid Argon Time Projection Chambers}
\author[\firstAuthorLast ]{\Authors}
\address{}
\correspondance{}
\extraAuth{}

\let\origincludegraphics\includegraphics
\renewcommand{\includegraphics}[2][]{\leavevmode\rule{0pt}{1pt}}
\maketitle
\let\includegraphics\origincludegraphics
\pagestyle{preprint}
\thispagestyle{preprintfirst}
\begin{abstract}
    Space-charge effects in liquid argon time projection chambers (LArTPCs) distort the electric field that drifts ionization electrons to the anode. This affects ionization charge recombination and shifts the reconstructed position of ionization electrons, worsening reconstruction performance if left uncorrected. To correct for these effects, traditional calibration methods use dedicated laser systems and/or cosmic-ray muons whose true endpoints and crossing points are inferred with input from a space-charge simulation. We present a self-supervised, physics-informed neural network that learns the drift-direction displacement map from the observed tracks alone. The network learns the map by using the deviation of cosmic-ray tracks from straight lines alongside a curvature penalty and boundary conditions at the faces of the detector. We validate the method on a ground-based LArTPC detector modeled after the Short-Baseline Near Detector (SBND)\footnote{Although pertaining to SBN, the work and conclusions presented in this publication are not to be considered as results from the SBN collaboration.}, and on a detector modeled after the proposed balloon-borne Gamma-Ray and AntiMatter Survey (GRAMS) experiment. With 500,000 Geant4-simulated cosmic-ray tracks, the learned maps agree with the reference distortion maps to 0.38~mm and 0.21~mm root-mean-squared error, respectively, corresponding to median percent errors of 10\% and 8\%. The distortion map shapes are reproduced closely, with correlation coefficients $\geq$ 0.98. The residual error is mainly a 5--7\% underestimate of the overall displacement amplitude. The method proves to be agnostic to distortion size and only moderately worsens with an order of magnitude fewer tracks as input to the network. When applied to publicly available data from the MicroBooNE LArTPC, the method is unable to reproduce the existing distortion map, and we discuss potential reasons for this under-performance. Our method provides a complementary approach to space-charge calibration, requiring neither dedicated calibration hardware nor a simulated distortion map, relying only on observed tracks and physical constraints.

\tiny
    \keyFont{ \section{Keywords:} Liquid argon time projection chamber, space charge effects, detector calibration; track reconstruction, self-supervised learning, physics-informed neural networks}
\end{abstract}

\flushbottom

\newpage

\section{Introduction}
\label{sec:intro}

Liquid argon time projection chambers (LArTPCs) are a central technology for modern and future neutrino experiments, such as MicroBooNE~\cite{MicroBooNE:2016pwy}, SBND~\cite{SBND:2026tee}, ICARUS~\cite{ICARUS:2023gpo}, and DUNE~\cite{DUNE:2021tad}. Charged particle imaging and reconstruction in LArTPCs relies on an accurately known and spatially uniform electric field across the detector active volume. Under the design assumption of uniformity, ionization electrons along charged particle tracks drift along parallel electric field lines from the trajectory to a planar sensor array. Non-uniformity in the electric field seen by ionization electrons, as they drift from where they are produced to the sensor arrays, leads to deviations along their drift path, and apparent distortions in the observed charged-particle trajectories~\cite{mooney2015microbooneexperimentimpactspace}. Therefore, any electric field non-uniformity must be measured and corrected to achieve the spatial and energy resolution required by current and future LArTPC experiments.

In surface, near-surface, and more generally high charged-particle flux LArTPC environments, a significant source of non-uniformity arises from an accumulation of slow-moving, positive argon ions produced by abundant ionization, mainly caused by cosmic-ray flux crossing the detector. In these detectors, the argon ion drift velocity~\cite{10.1063/1.334552} is many orders of magnitude smaller than the electron drift velocity, allowing the former to sit in the TPC for minutes at a time~\cite{Antonello:2020qht}. This allows the charge to behave like a weak lens on the drift electrons, bending their drift paths such that the reconstructed charged-particle tracks are displaced from their true positions. This is often referred to as the ``Space-Charge Effect'' (SCE). 

A variety of approaches have been developed to measure the resulting spatial distortions. MicroBooNE~\cite{MicroBooNE:2016pwy} provides examples of the two main strategies. The first is using a steerable UV-laser system~\cite{MicroBooNE:2019klk} to produce ionization tracks along known straight trajectories. This gives a direct reference for calibration, but requires dedicated hardware inside the detector. The second method is data-driven and uses through-going cosmic-ray muons~\cite{MicroBooNE:2020kca}. The distortion in the interior is measured from pairs of near-crossing tracks whose true trajectories must intersect, and at detector faces it is taken from the reconstructed endpoints of tracks with a known start time. It relies on a space-charge simulation, rescaled to the data, to account for the distortion at the detector boundaries. The approach we present mixes elements of both methods. It assumes straightness of true charged-particle trajectories as a reference, like the laser method, and makes use of only tracks that can be taken from the data, like the cosmic-ray muon method; however, it makes use of every point along each cosmic-ray track and no simulated distortion map enters the inference.

In this work, we introduce a self-supervised, physics-informed neural network for mapping space-charge-induced spatial distortions. Instead of learning from point by point ground truth, we infer the distortion map by enforcing physically motivated constraints on the observed data. In particular, the inferred correction is constrained by the approximate straightness of through-going cosmic-ray trajectories, the expected behavior of distortions near detector boundaries, and the smooth spatial variation of the underlying field. Our design is motivated by the aim of using only routinely collected cosmic-ray track data and utilizing all of the information the tracks carry. We recover a full map by fitting all tracks jointly. A neural network provides a continuous, differentiable representation of the map. Its derivatives let us directly impose the expected smoothness of the field, while detector boundary conditions can enter as additional terms in the loss. This format allows us to add information beyond that given by approximate straightness constraints. Training is self-supervised. The loss makes use of only the observed tracks, and no ground truth information is provided. 

The Gamma-Ray and AntiMatter Survey (GRAMS)~\cite{Aramaki:2019bpi} is a prime candidate platform for the application of this approach. GRAMS is a proposed balloon-borne LArTPC designed for detection of cosmic antimatter and MeV-scale gamma rays in the upper atmosphere. Its active volume has a slab-like geometry, thinner than that of large neutrino LArTPCs. During flight, the GRAMS LArTPC is subject to through-going tracks that traverse relatively short distances through the active volume. These tracks sample the detector volume efficiently and the shorter propagation distance limits the opportunity for physical effects such as multiple Coulomb scattering to produce curvature unrelated to the space-charge distortion. A data-driven approach is further attractive for a balloon-borne detector, where a dedicated laser calibration system would add mass, power, and complexity to the payload. However, we also seek to demonstrate that the method is more broadly applicable, and therefore study its application to a surface LArTPC detector with a detector model inspired by the SBND design~\cite{MicroBooNE:2015bmn}. This will serve as a representative detector for general surface neutrino LArTPC experiments, and we will refer to it as the ``surface LArTPC'' going forward, in contrast with the ``high-altitude LArTPC'' (GRAMS). 

We investigate the method through three studies designed to progressively test the method's assumptions. Throughout the work, we focus on the drift-direction component of the space-charge displacement, which tends to dominate in the bulk of the detector~\cite{MicroBooNE:2020kca,Antonello:2020qht}. We simulate the surface LArTPC and high-altitude LArTPC distortion maps following a standard procedure~\cite{MicroBooNE:2020kca, mooney2015microbooneexperimentimpactspace}. We first consider a controlled setting with each distortion map applied to simulated perfectly-straight tracks. This study allows us to establish whether the distortion field can be recovered from track straightness and geometric constraints alone. It also lets us isolate and test the effects of distortion scale. We then replace the straight tracks with Geant4-generated charged particle trajectories, introducing realistic particle propagation with curvature effects unrelated to space charge. Here, we study the model's resilience to this added curvature effects, as well as how the reconstruction accuracy depends on the number of available tracks. Finally, we examine the method's performance on the MicroBooNE Open Dataset~\cite{MicroBooNE:2022vou, Cerati:2023rtv} as a more challenging extension. In this final setting, large gaps in spatial coverage of the active detector volume and transverse direction distortions, along with reconstruction effects such as uncertainty in each track's start time and imperfect matching of hits across wire planes into 3-D space-points, provide a real world test of where the assumptions underlying the self-supervised procedure can break down. These studies provide a comprehensive overview of the viability of applying the self-supervised method to spatial distortion prediction, moving from a controlled demonstration of the method, to a realistic simulation of the intended application, to a first test on real detector data. 

The paper is organized as follows. Section~\ref{sec:Methods} gives a formalized description of the distortion mapping problem and describes the geometric baseline, network and training we propose. Section~\ref{sec:Datasets} details the detector configurations and reference maps, as well as the three studies we perform: simplified tracks, Geant4 tracks and MicroBooNE data. Section~\ref{sec:Results} presents the results of each study and Section~\ref{sec:discussion} discusses the takeaways about the method and its limitations. Finally, we conclude in Section~\ref{sec:Conclusion}.

\section{Materials and Methods}
\label{sec:Methods}

\subsection{Problem Formulation}
\label{sec:PF}

\subsubsection{Distortion Mapping as an Inverse Problem}

In a LArTPC, ionization electrons produced at a true position $\textbf{r}^{(true)} = (x^{(true)}, y^{(true)}, z^{(true)})$ drift to the anode plane (defined at a fixed $z$) along electric field lines. When the drift field is impacted by space-charge effects, the reconstructed coordinates $\textbf{r}^{(obs)}$ will differ from $\textbf{r}^{(true)}$ by a spatial displacement field $\Delta \boldsymbol{r}(\boldsymbol{r}^{(true)})$ such that: 
\begin{equation}
    \textbf{r}^{(obs)} = \textbf{r}^{(true)} + \Delta \boldsymbol{r}(\boldsymbol{r}^{(true)})
    \label{eq:eq2.1}
\end{equation}
This $\Delta \boldsymbol{r}$ is what we refer to as a distortion map. The objective of this work is to learn this distortion map, so that the true spatial information can be recovered from the distorted observations. 

Throughout this work we focus primarily on the drift-direction displacement $\Delta x(\boldsymbol{r})$. It is typically the dominant component in the bulk of the detector, though near the detector boundary the transverse components  $\Delta y(\boldsymbol{r})$ and $\Delta z(\boldsymbol{r})$ can be comparable in size~\cite{MicroBooNE:2020kca}. The transverse components can be included in the same framework, but we leave this extension to future work.

We represent the $k$th reconstructed track as a set of 3-D points ordered in the drift-direction dimension
\begin{equation}
    \Gamma_k^{(obs)} = \{ \boldsymbol{r}^{(obs)}_{k,i} \}_{i=1}^{N_k}
\end{equation}
with $N_k$ being the total number of points in track $\Gamma_k^{(obs)}$.

Given a set of observed trajectories $\{ \Gamma_k^{(obs)} \}$, the inverse problem is to determine a function $f_{\theta}(\mathbf{r}) \approx \Delta x(\mathbf{r})$ across the detector volume. $\theta$ denotes the model parameters (neural-network weights and biases) optimized during training by minimizing a loss function $\mathcal{L}(\theta)$. The learned distortion map is applied pointwise to the drift coordinate of each observed point,
\begin{equation}
x^{(corr)}_{k,i} = x^{(obs)}_{k,i} -f_\theta\big(\mathbf{r}^{(obs)}_{k,i}\big),
\end{equation}
with the transverse coordinates unchanged, giving the corrected track
\begin{equation}
    \Gamma_k^{(corr)} = \{ \boldsymbol{r}^{(corr)}_{k,i} \}_{i=1}^{N_k}
\end{equation}

\subsubsection{Physically Motivated Priors}
\label{sec:priors}

We pose the following physically motivated priors to guide the inference procedure.
\begin{enumerate}
    \item \textbf{Track Geometry:} Through-going charged particle tracks (cosmic-ray muons in surface LArTPC and MicroBooNE studies, cosmic-ray muons, protons and alpha particles in the high-altitude LArTPC study) are approximately straight over detector scales relevant to the distortions considered in this work. The method does not try to reconstruct or correct for any physical processes that bend tracks.
    \item \textbf{Boundary Consistency:} The drift-direction displacement on the faces of the detector volume is small. Spatial distortion maps across different LArTPCs in prior studies on SCE (~\cite{Antonello:2020qht,MicroBooNE:2020kca}) typically have zero or close to zero values near the boundary. At the anode the distortion is truly exactly zero. At the cathode, the displacement may be non-negligible, but its average can be calculated from tracks that cross both the anode and the cathode (Section~\ref{sec:objective}). 
    \item \textbf{Time stability:} The SCE distortion map is assumed to be constant over the time period in which all $\Gamma^{(obs)}_k$ are collected. As long as the cosmic-ray flux and drift electric field are stable, this is true. 
    \item \textbf{Spatial Smoothness:} The spatial distortions are created by space charge spread across the drift volume and so should vary smoothly over distances comparable to the drift length.
\end{enumerate}

\subsection{Distortion Estimation with Self-Supervised Neural Network}
\label{sec:NN}

Self-supervised learning refers to training procedures in which the supervisory signal is generated from the data itself, rather than from externally supplied “ground truth” targets~\cite{Jing2019}. In our setting, the signal comes from the priors of Section~\ref{sec:priors}. The learned map should make the observed tracks consistent with straight underlying trajectories, while satisfying boundary conditions on the detector faces and varying smoothly. 

This section first describe how using the straightness prior a direct geometric estimate is built from the measurements (Section~\ref{sec:baseline}), then discusses the neural-network representation of the map (Section~\ref{sec:model_rep}) and the training objective (Section~\ref{sec:objective}).

\subsubsection{Geometric Baseline}
\label{sec:baseline}

Consider an observed, through-going track $\Gamma_k^{(obs)}$ with endpoints $\mathbf{r}^{(obs)}_{k,1}$ and $\mathbf{r}^{(obs)}_{k,N_k}$. We construct the straight line between them,
\begin{equation}
L_k = \left\{\, \mathbf{r}^{(\mathrm{obs})}_{k,1} + p\,\mathbf{s}_k \;:\; 0 \le p \le 1 \,\right\},
\qquad \mathbf{s}_k = \mathbf{r}^{(\mathrm{obs})}_{k,N_k} - \mathbf{r}^{(\mathrm{obs})}_{k,1},
\end{equation}
where $\mathbf{s}_k$ is the vector joining the observed endpoints.  If there were no distortions in the track, Priors 1 and 2 suggest all points should lie on this line. For each observed point $\mathbf{r}^{(obs)}_{k,i}$, we calculate the closest point on the line $\mathbf{r}^{(baseline)}_{k,i}$, which serves as the reference point for where we expect the point to be: 
\begin{equation}
    \mathbf{r}^{(baseline)}_{k,i} = \mathbf{r}^{(obs)}_{k,1} + p_{k,i}\, \mathbf{s}_{k}, \qquad 0 \le p_{k,i} \le 1, i \in \{1... N_k\}
\end{equation}
where
\begin{equation}
p_{k,i} = \frac{\big(\mathbf{r}^{(obs)}_{k,i} - \mathbf{r}^{(obs)}_{k,1}\big)\cdot\mathbf{s}_k}
               {|\mathbf{s}_k|^2},
\end{equation}
We can capture an initial estimate the drift-direction distortion by computing the difference in the drift direction between the observed point and its reference point:
\begin{equation}
\Delta x_{k,i}^{(baseline)} = (\mathbf{r}^{(obs)}_{k,i} - \mathbf{r}^{(baseline)}_{k,i}) \cdot \hat{x}.
\label{eq:offset}
\end{equation}
This displacement $\Delta x_{k,i}^{(baseline)}$ is what we measure. However, even if the true track was exactly a straight line, the actual drift-direction displacement $\Delta x_{k,i}$ would not be equivalent to $\Delta x_{k,i}^{(baseline)}$. 

Consider an arbitrary displacement $\Delta x_{k,i}$ along the drift axis. Let $\theta_k$ be the angle between the track's line and the drift axis. The displacement will therefore have two components: 

\begin{itemize}
  \item A component along the line of size $\Delta x_{k,i}\cos\theta_k$. This piece just shifts the point along the track and therefore leaves no observable displacement.
  \item A part perpendicular to the line of size $\Delta x_{k,i}\sin\theta_k$. This is observable.
\end{itemize}

However, the displacement we record in Eq~\ref{eq:offset} is measured along the drift axis, not perpendicular to the line of the track. This perpendicular component makes an angle $90^\circ - \theta_k$ with the drift axis, so its drift-direction component is $\Delta x_{k,i}\sin\theta_k \cdot \cos(90^\circ - \theta_k) = \Delta x_{k,i}\sin^2\theta_k$. Collectively, they give us:
\begin{equation}
\Delta x^{(\mathrm{baseline})}_{k,i} = w_k\,\Delta x_{k,i} + \varepsilon_{k,i},
\qquad
w_k \equiv \sin^2\theta_k = 1 - \frac{(\mathbf{s}_k\cdot\hat{\mathbf{x}})^2}{|\mathbf{s}_k|^2}.
\label{eq:w_k}
\end{equation}

where $\varepsilon_{k,i}$ is the noise term, representing the part of the displacement not caused by space charge but by other physical processes like Multiple Coulomb Scattering or delta rays. This noise has a mean of 0 and some variance $\sigma^2$. At this stage, Equation~\eqref{eq:w_k} assumes the track endpoints as undistorted. This assumption is removed when we move beyond the baseline to the full model.

We can produce a better estimate of the displacement at each point by dividing by $w_k$:
\begin{equation}
\widehat{\Delta x}_{k,i} = \frac{\Delta x^{(\mathrm{baseline})}_{k,i}}{w_k} = \Delta x_{k,i} + \frac{\varepsilon_{k,i}}{w_k}.
\label{eq:delta_x_est}
\end{equation}
However, although the central displacement is now more well estimated, we now amplify the noise by $1/w_k$. A track at an angle $\theta_k \approx 18^\circ$ ($w_k = 0.1$) is now ten times as noisy. The displacements of tracks nearly parallel to the drift axis are therefore dominated by their noise terms. 

We construct a baseline map to serve as a starting point for the network based on these approximations. We assign each track point to the voxel $v$ that contains its projection $\mathbf{r}^{(\mathrm{baseline})}_{k,i}$. To construct the baseline map we take a weighted average within a given voxel, taking the standard approach of weighting each value by the inverse of its variance, here $w_k^2/\sigma^2$. Since $\sigma$ is the same for all points, it cancels, and the baseline map is
\begin{equation}
B_v = \frac{\sum_{(k,i)\in v} w_k^2\,\widehat{\Delta x}_{k,i}}{\sum_{(k,i)\in v} w_k^2}
    = \frac{\sum_{(k,i)\in v} w_k\,\Delta x^{(\mathrm{baseline})}_{k,i}}{\sum_{(k,i)\in v} w_k^2}.
\label{eq:baseline_map}
\end{equation}

\subsubsection{Model Representation}
\label{sec:model_rep}

The map is represented by a scalar function $\phi_\theta$, a multi-layer perceptron (MLP) with four hidden layers of width 128 and SiLU (sigmoid linear unit) activations. Detector coordinates are mapped to a normalized volume $\mathbf u_{k,i} = \mathrm{norm}(\mathbf r_{k,i}), \mathbf{u} \in [-1, 1]^3$. The predicted
displacement is the drift-direction derivative of $\phi_\theta$, scaled back to physical units,
\begin{equation}
f_\theta(\mathbf{r}) = h_x\, \frac{\partial \phi_\theta}{\partial u_x}(\mathbf{u}),
\label{eq:model}
\end{equation}
computed by automatic differentiation. 
Note the potential form is only a regularizing parameterization: $\phi_\theta$ is not identified with the physical electrostatic potential.

\subsubsection{Training Objective}
\label{sec:objective}

Training proceeds by minimizing a weighted sum of loss terms. Here, the coefficients $\lambda_{\mathrm{line}}$ , $\lambda_{\mathrm{bnd}},$ and $\lambda_{\mathrm{smooth}} $are nonnegative hyperparameters that determine the relative strength of the corresponding loss contributions:
\begin{equation}
    \mathcal{L}(\theta) = \lambda_{line}\mathcal{L}_{line}(\theta) + \lambda_{bnd}\mathcal{L}_{bnd}(\theta) + 
    \lambda_{smooth}\mathcal{L}_{smooth}(\theta)
\end{equation}

\paragraph{Straight Line term:} The straight line term compares the network prediction to the measured displacement in Eq.~\ref{eq:offset}. The predicted map is first converted into the measured displacement it would produce using Eq.~\ref{eq:w_k}, but now we account for the shift in the line created by the displacement of the tracks endpoints:
\begin{equation}
    \Delta x_{k,i}^{(pred)} = w_k \big[ f_\theta(\mathbf{r}_{k,i})
  - (1 - p_{k,i})\, f_\theta(\mathbf{r}^{(obs)}_{k,1}) - p_{k,i}\, f_\theta(\mathbf{r}^{(obs)}_{k,N_k}) \big]
\end{equation}
The first term in the bracket is just the predicted displacement of the point itself. However, because we are now allowing the endpoints to be displaced as well, the straight line is shifted at the point's position by an amount interpolated linearly between the two endpoint displacements. The last two terms subtract this shift. We then take the mean squared difference between predicted and measured displacements over a batch $\mathcal{B}$ of points:
\begin{equation}
\label{eq:line_loss}
\mathcal{L}_{line} = \frac{1}{|\mathcal{B}|} \sum_{(k,i)\in\mathcal{B}}
  \Big(\Delta x_{k,i}^{(pred)}
  - \Delta x_{k,i}^{(baseline)} \Big)^2 .
\end{equation}

\paragraph{Smoothness term:} The smoothness prior is imposed by penalizing the curvature of the predicted displacement,
\begin{equation}
\mathcal{L}_{smooth} = \ell^4 \langle w^2 \rangle\, \frac{1}{M} \sum_{m=1}^{M}
  \big( \nabla^2 f_\theta(\mathbf{c}_m) \big)^2 ,
\end{equation}
where $\nabla^2 f_\theta$ is the Laplacian of $f_\theta$. The Laplacian is evaluated in physical coordinates. At each point, we consider its six neighbors at a fixed distance ($\mathcal{O}(1)$~cm, changed based on detector size) away along $\pm x,\pm y,\pm z$. The Laplacian is then evaluated by taking the standard finite-difference combination of these seven values. This is done so the penalty acts the same in all directions, regardless of grid spacing.

The pre-factors adjust the strength of the smoothness term relative to the data term. $\langle w^2 \rangle$ accounts for the dilution of the offsets, and $\ell$ acts approximately as a smoothing length.  Structure on scales larger than $\ell$ is considered important, while scatter on smaller scales is suppressed. The smoothness length is chosen through a process described in Section~\ref{sec:training_eval}.

\paragraph{Boundary term:} The boundary prior is imposed on the faces of the detector volume. At each step the predicted displacement at points on the faces is penalized as
\begin{equation}
\mathcal{L}_{bnd} = \lambda_a \left\langle f_\theta^2 \right\rangle_{anode} + \lambda_c \mathcal{L}_{cathode} + \lambda_w \left\langle f_\theta^2 \right\rangle_{walls}.
\end{equation}
We are able to constrain the cathode specifically by using tracks that cross both the anode and the cathode. These tracks span the known full drift length $D$ between the anode and cathode. The observed drift direction length of a track $k$ is distance between its first observed point and last observed point in the drift direction.
\begin{equation}
L_k^{(obs)} = \left| x_{k,N_k}^{(obs)} - x_{k,1}^{(obs)} \right| .
\label{eq:extent}
\end{equation}
Because the displacement at the anode is 0, any difference between $L_k^{(obs)}$ and $D$ must be from the displacement of the point at the cathode. We average over the set $C$ of crossing tracks to produce 
\begin{equation}
\bar{\Delta}_{\text{cathode}} = D - \frac{1}{|C|} \sum_{k \in C} L_k^{(obs)}
\label{eq:cathode_measure}
\end{equation}
We use $\bar{\Delta}_{\text{cathode}}$ as an initial target for the model's predicted displacement at the cathode.
\begin{equation}
\mathcal{L}_{cathode} = \left( \left\langle f_\theta \right\rangle_{cathode} - \bar{\Delta}_{\text{cathode}} \right)^2 .
\label{eq:cathode_avg}
\end{equation}
This requires neither a simulated distortion map nor additional hardware. The change in the displacement across the cathode can be subsequently learned from the tracks. On the side walls we just use the zero displacement condition. We cannot use the average method we use for the cathode there because tracks can cross a side wall at any drift coordinate, whereas the cathode has a known drift coordinate. So there is no comparison to be made.

\subsection{Training, Model Selection and Evaluation}
\label{sec:training_eval}

The network is first fitted to the geometric baseline of
Section~\ref{sec:baseline} and is then trained on batches of tracks using the Adam optimizer with a decaying learning rate. Neither the reference distortion map nor the undistorted trajectories enter training at any stage. In the simulation studies they are used only for evaluation. A random 10\% of tracks is held out of training, and the data loss on these tracks is monitored throughout. Because it requires no knowledge of the true map, it can be used to choose the smoothing length $\ell$, which controls the balance between noise and bias.

In the simulation studies, the learned map is evaluated on the reference grid and compared with the reference map through the pointwise error
\begin{equation}
\Delta_{err} \equiv \Delta_{true} - \Delta_{pred}.
\end{equation}
We drop the $x$ from $\Delta x_{true}$ and $\Delta x_{pred}$ moving forward as the drift direction is not always the $\hat{x}$ direction. The primary metrics are the root-mean-squared error (RMSE) over all voxels and the median percent error $100\,|\Delta_{err}| / |\Delta_{true}|$, evaluated over voxels where $|\Delta_{true}|$
is at least 5\% of its peak value, because the displacement passes through zero inside the detector and the ratio is meaningless there.
Two further quantities separate errors of size from errors
of shape: the best-fit scale factor and the pearson correlation coefficient,
\begin{equation}
s = \frac{\sum \Delta_{pred}\, \Delta_{true}}{\sum \Delta_{true}^2}, \qquad
r = \frac{\operatorname{cov}(\Delta_{pred}, \Delta_{true})}{\sigma_{\mathrm{pred}}\,\sigma_{\mathrm{true}}}
\end{equation}
where $\sigma$ refers to the standard deviation and "cov" the covariance. $r$ measures how well a map reproduces the shape of the reference independent of amplitude, which is measured by $s$. $s = 1$ indicates the correct overall amplitude and $r = 1$ the correct spatial pattern. 
We also inspect the full distributions of absolute and percent error and their spatial pattern, since localized structure in the error can matter even when global averages are small.

\section{Applications}
\label{sec:Datasets}

We evaluate the self-supervised distortion-mapping procedure in two detector configurations with different geometries. The first is modeled after the SBND design, representative of large LArTPCs used for neutrino detection at approximately sea level with no significant overburden shielding. We refer to this as ``Surface LArTPC''. The second is modeled after GRAMS, a balloon-borne LArTPC with significantly smaller dimensions, subject to cosmic rays at high altitude. We refer to this as ``high-altitude LArTPC''. We simulate a space-charge distortion map as the reference for each detector (Section~\ref{sec:detectors}). We use two different kinds of generated track samples in each detector. We apply the reference distortion map to these tracks to produce the observed, distorted tracks for each study. We first distort tracks that are generated as perfectly-straight lines, and use them as input to the network model in order to test if the self-supervised method is able to accurately reconstruct the reference map under idealized conditions, as well as test the effects of changing the distortion size (Section~\ref{sec:simplified}). We then distort generated particle tracks using Geant4~\cite{GEANT4:2002zbu}, adding in realistic particle propagation, in particular multiple Coulomb scattering, which bends tracks independently of the distortion
(Section~\ref{sec:geant4}). In all studies, the reference map and undistorted tracks are only used in creating the observed tracks and in evaluating the network model performance. The model itself only has access to the distorted tracks. Finally, we apply the method to observed cosmic tracks from the MicroBooNE Open Dataset, where we compare to distortion map measurements by the MicroBooNE collaboration~\cite{MicroBooNE:2020kca} (Section~\ref{sec:Datasets_ub}).

\subsection{Detector Configurations and Reference Maps}
\label{sec:detectors}

Table~\ref{tab:detectors} summarizes the two detector configurations and their reference maps. 

\begin{table}[htbp]
\centering
\small
\caption{Detector configurations and reference distortion maps.}
\label{tab:detectors}
\begin{tabular}{lcc}
\hline
& Surface LArTPC                       & High-altitude LArTPC                
\\
\hline
Active volume ($x \times y \times z$) & $4 \times 4 \times 5$~m$^3$  & $140 \times 140 \times 20$~cm$^3$ \\
Drift direction                      & $x$                              & $z$                                \\
Drift volumes                      & 2 (central cathode)             & 1                                \\
Drift length                       & 200~cm                          & 20~cm                            \\
Drift field                        & 500~V/cm                        & 500~V/cm                         \\
Ionization rate                    & $2 \times 10^{-10}$~C/m$^3$/s   & $7 \times 10^{-8}$~C/m$^3$/s  \\
Map grid (voxels)                   & $49 \times 49 \times 61$         & $71 \times 71 \times 21$         \\
Voxel spacing                       & 8.33~cm                         & 1~cm ($z$), 2~cm ($x$, $y$)      \\
\hline
\end{tabular}
\end{table}

\subsubsection{Surface LArTPC}
\label{sec:sce_sim_sbnd}

The surface LArTPC configuration has a detector volume of 4~m $\times$ 4~m $\times$ 5~m in $x,y,z$ respectively~\cite{MicroBooNE:2015bmn}. It is assumed to have a nominal drift field $\vec{E_0} = \pm$ 500~V/cm ($\hat{x} + 0 \hat{y} + 0 \hat{z}$) and a central cathode defining two drift regions. The field points toward the cathode, so ionization electrons drift away from it toward the anodes at $x= \pm$ 200~cm.

We generate the reference map for the surface LArTPC configuration using the simulation method of Refs.~\cite{MicroBooNE:2020kca, mooney2015microbooneexperimentimpactspace} for an assumed ionization creation rate of $2 \times 10^{-10}$~C/m$^3$/s~\cite{MicroBooNE:2016quc}. Positive ions are created uniformly in the active volume and drift to the cathode, producing a space-charge density that rises linearly from zero at the anode. The change in the electric field is computed using a Fourier-series solution of Poisson's equation and the displacements by tracing drift electrons through the field to the anode.  

\begin{figure}[htbp]
    \centering
    \begin{minipage}[t]{0.4\textwidth}
        \centering
        \includegraphics[width=\linewidth, trim=5 5 5 5, clip]{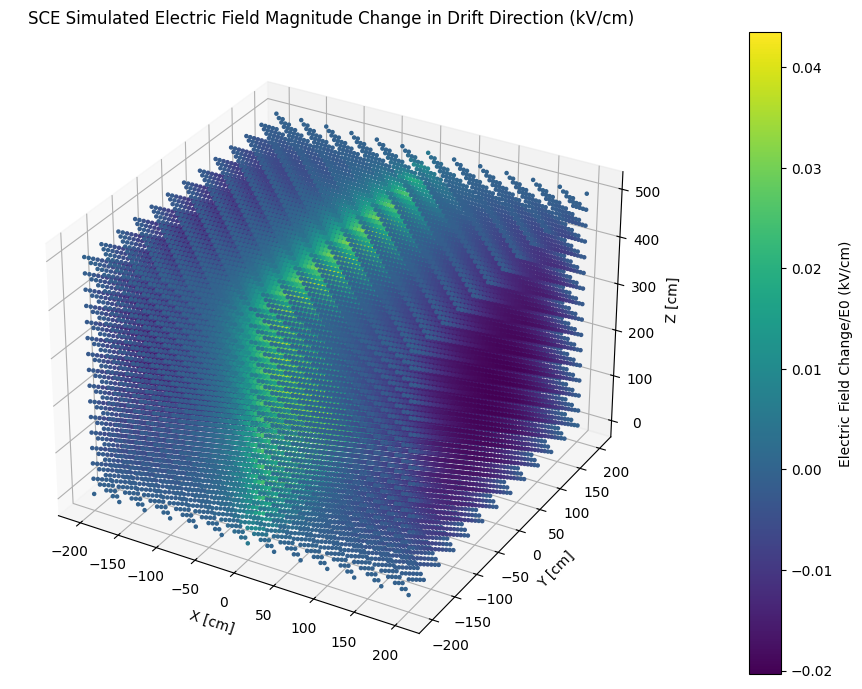}\\
        {\small (a)}
    \end{minipage}\hfill
    \begin{minipage}[t]{0.4\textwidth}
        \centering
        \includegraphics[width=\linewidth, trim=5 5 5 5, clip]{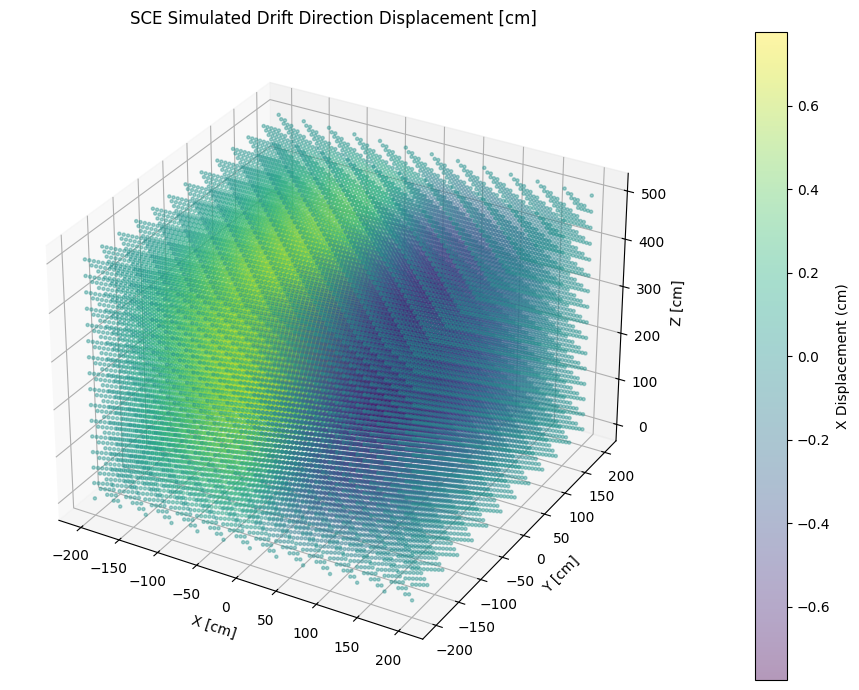}\\
        {\small (b)}
    \end{minipage}
    \caption{Reference maps for the surface LArTPC configuration: (a) the drift-direction electric
    field perturbation $\Delta E_x / E_0$, as a fraction of the nominal field $E_0$, and (b) the
    drift-direction displacement $\Delta x$.}
    \label{fig:3d_dist_field}
\end{figure}

The map consists of a three-dimensional map of the drift-direction electric field perturbation and the corresponding drift-coordinate distortion map shown in Figure~\ref{fig:3d_dist_field} on a grid of 49 $\times$ 49 $\times$ 61 voxels spaced 8.33~cm apart in each direction. The drift-direction displacement vanishes at the anode and cathode and is near zero at each of the faces but grows toward the center. The average displacement at the cathode measured from the observed tracks is $\bar{\Delta}_{\text{cathode}} \approx 0$~cm, which agrees with the reference map.

\subsubsection{High-altitude LArTPC Detector}
\label{sec:det_grams}

The high-altitude LArTPC detector volume has a slab-like geometry of approximately 140~cm $\times$ 140~cm $\times$ 20~cm in $x,y,z$ respectively. This geometry differs substantially from the larger, more cubic configurations considered in the controlled study and in conventional neutrino LArTPCs. It has only one drift volume, with the drift direction being along the $z$ direction. The anode is at $z = +10$~cm and the cathode at $z = -10$~cm.

We generate the reference map for the high-altitude LArTPC configuration using the simulation method of Refs.~\cite{MicroBooNE:2020kca, mooney2015microbooneexperimentimpactspace}, adapted to the GRAMS detector geometry. This is done the same way as in Section~\ref{sec:sce_sim_sbnd}. For GRAMS, we use a drift field of 500~V/cm and an ionization creation rate of $7 \times 10^{-8}$~C/m$^3$/s, estimated using cosmic-ray flux spectra from EXPACS/PARMA~\cite{Sato:2015kfg} at an altitude of 30~km, for the GRAMS detector geometry as simulated in GramsSim\footnote{\url{https://codeberg.org/wgseligman/GramsSim}}. The electron drift speed is taken from a parameterization of measurements at 89~K~\cite{MicroBooNE:2020kca}, so we assume the liquid argon is at or near this temperature.

\begin{figure}[htbp]
    \centering
    \includegraphics[width=0.6\textwidth]{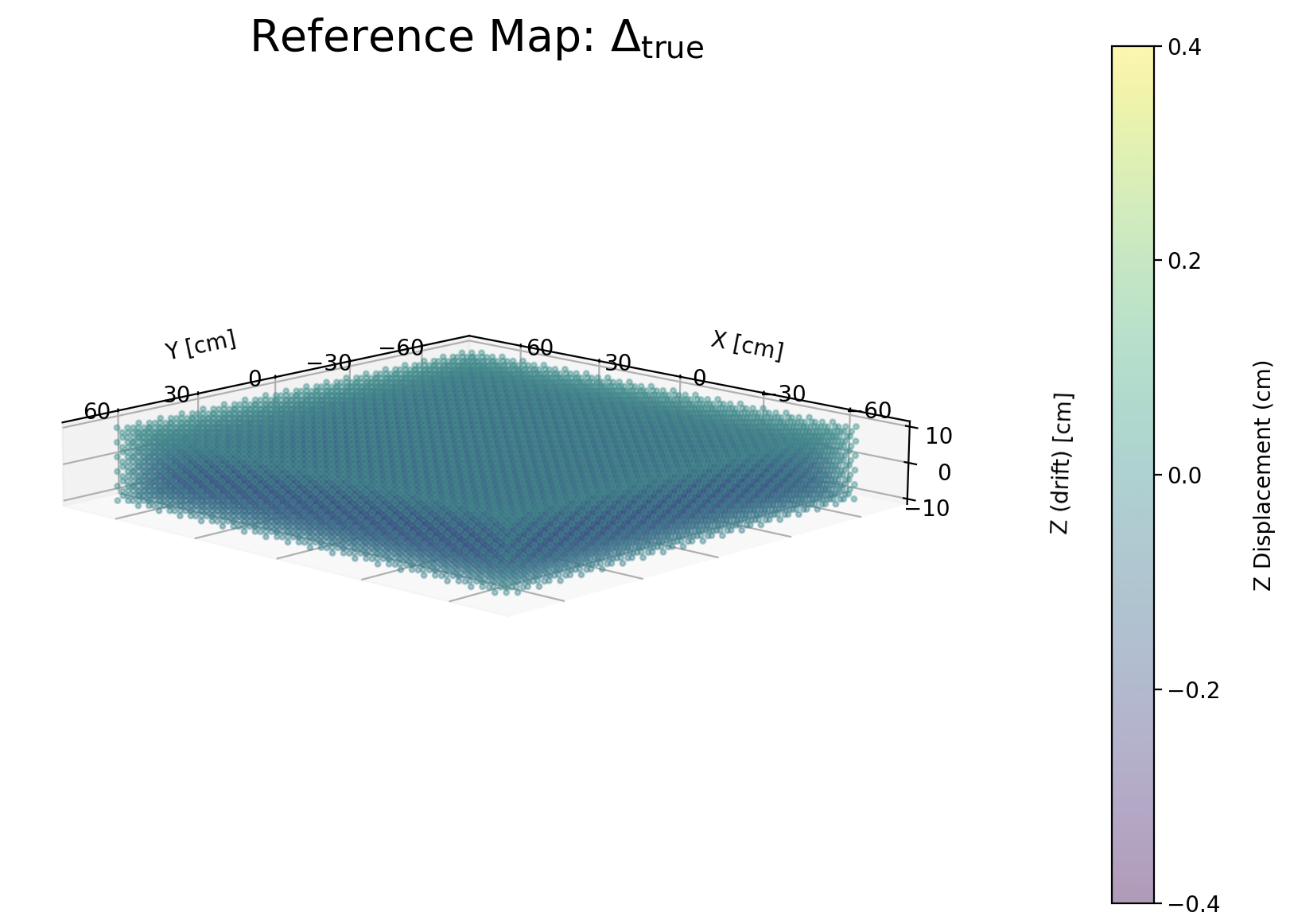}
    \caption{3D visualization of the simulated drift coordinate distortion map $\Delta z$ in the high-altitude LArTPC configuration}
    \label{fig:grams_gt}
\end{figure}

Figure~\ref{fig:grams_gt} shows the resulting drift-coordinate distortion map. Note the drift-direction is $\hat{z}$ for GRAMS. The map is divided into a grid of $21 \times 71 \times 71$ voxels, with 1~cm spacing along the drift direction and 2~cm in the transverse directions. The map shows reconstructed positions tend to be shifted toward the cathode. The largest shift is around 0.30~cm. The displacement vanishes at the anode and is about -0.043~cm at the cathode. The average displacement at the cathode measured from the observed tracks is $\bar{\Delta}_{\text{cathode}} \approx$ -0.043~cm, which agrees with the reference map.

\subsection{Simplified Tracks}
\label{sec:simplified}

We first test the method under idealized conditions in which the undistorted trajectories are exactly straight line segments and all track curvature comes from the applied distortion. Each undistorted track $\{\boldsymbol{r}^{(true)}_i\}$ is distorted point by point with $\boldsymbol{r}^{(obs)}_i = \boldsymbol{r}^{(true)}_i + \Delta\boldsymbol{r}(\boldsymbol{r}^{(true)}_i)$, where $\Delta \boldsymbol{r}$ is taken from the simulated distortion map. In the default test, only the drift-direction distortion is kept. The displacement at each point is obtained by trilinear interpolation of the reference map, so that tracks deform continuously.

We also perform a stress test of the method's dependence on the size of the distortions by multiplying each map by a large scale factor before applying it to the tracks. The reference map used for evaluation is multiplied by the same factor. The scales are chosen for each map to make the maximum distortion the same fraction, $\sim$8\%, of the drift length. For the surface LArTPC a scale factor of 20 gives about 15.5~cm over 200~cm while for the high-altitude LArTPC a scale factor of 5.3 gives about 1.6~cm over 20~cm.

\subsubsection{Surface LArTPC}
\label{sec:sim_track_sbnd}

\begin{figure}[htbp]
    \centering
    \includegraphics[width=0.6\textwidth]{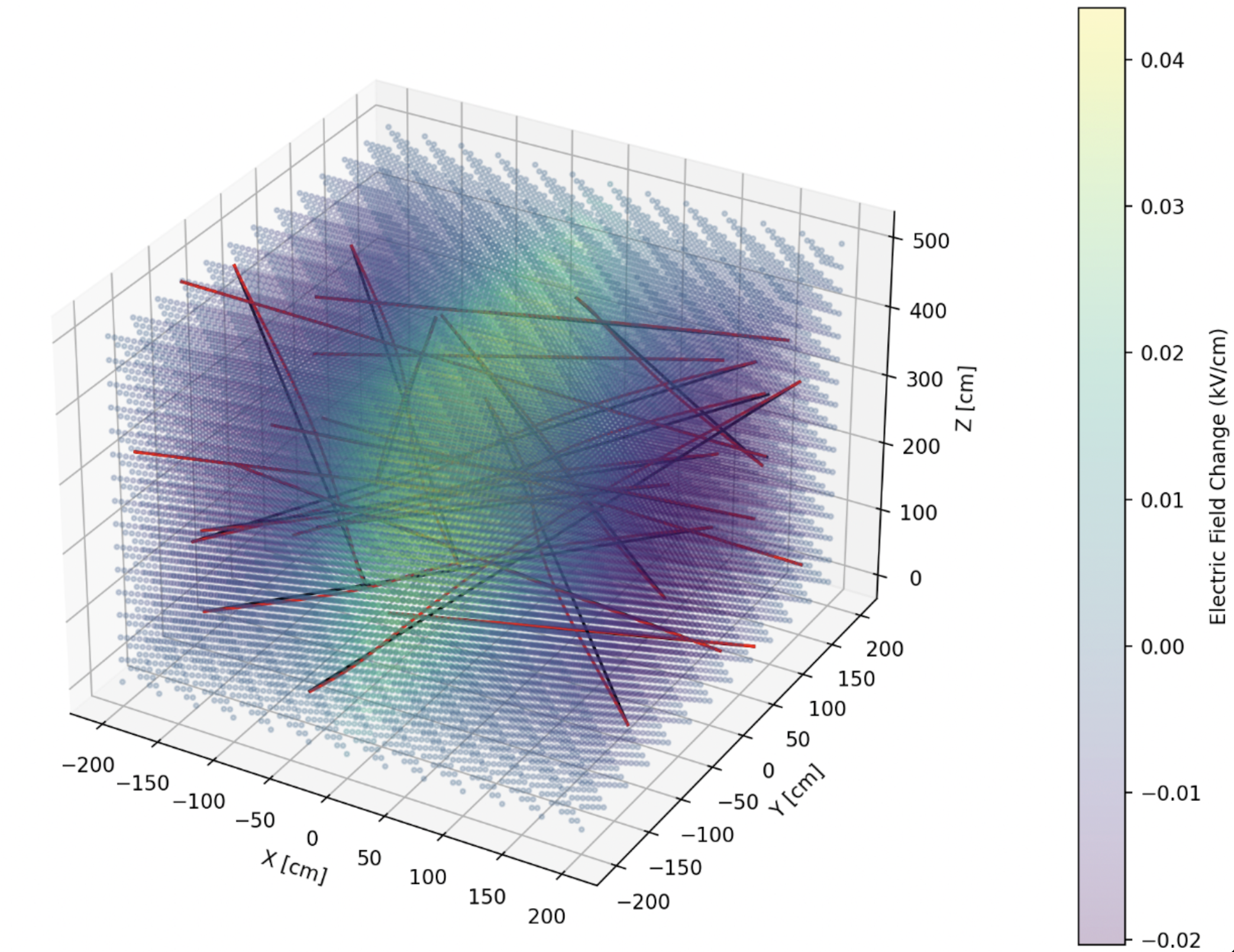}
    \caption{Example simplified tracks in the surface LArTPC configuration. Black lines show undistorted
    straight tracks and red lines show their distorted counterparts. The deformation is largest toward the detector interior and decreases near the boundaries.}
    \label{fig:sim_paths}
\end{figure}

Straight-line tracks are generated through the surface LArTPC active volume by sampling starting points uniformly from a randomly chosen boundary face, and a direction with a uniform angular distribution. The track trajectory is then advanced in fixed spatial increments of 3~mm until the next step would exit the active volume, at which point track generation terminates. For training we require that all tracks cross the central cathode plane at $x=0$ so that every track samples both drift volumes and constrains the map across the cathode. Figure~\ref{fig:sim_paths} shows example tracks before and after distortion. We generate 100,000 tracks which cover every voxel of the reference grid with a median of 809 track points per voxel.

\subsubsection{High-altitude LArTPC Detector}
\label{sec:sim_track_grams}

For the high-altitude LArTPC, tracks are injected with an isotropic distribution. Each track begins from a surface 1~mm outside a face of the detector, with the face chosen with probability proportional to its area. The position is then sampled uniformly over the face, with the direction of the track drawn from a cosine-weighted distribution over the inward hemisphere. Notably, this means $\sim$ 78\% of all tracks enter though the two large 140 $\times$ 140~cm faces. Only events in which the primary particle exits the active liquid-argon volume are retained, ensuring that the final sample consists of through-going tracks. Each accepted track is recorded from its entry point on a face of the active volume to its exit point, with points at least every 1~cm in between. This is done to match the scale on which the distortion map varies (1\,cm along the drift and 2\,cm transversely). Sampling more finely would only add points whose distortions are strongly correlated with their neighbors and therefore would add no further information about the map. We generate 500,000 tracks which cover every voxel of the reference grid with a median of 161 points per voxel.

\subsection{Geant4 Tracks}
\label{sec:geant4}

Real trajectories are bent by multiple Coulomb scattering (MCS) even in the absence of space charge, and particles may decay or interact along their paths as well. To test the method under these conditions, we generate trajectories using the Geant4 Monte Carlo simulation toolkit~\cite{GEANT4:2002zbu} with the FTFP$\_$BERT reference physics list, using its default settings for all particle species. The resulting tracks include realistic particle-propagation effects, such as radiative energy loss and MCS. The reference distortion map is then applied to the generated trajectory points as in Section~\ref{sec:simplified}.

The model has no way of distinguishing curvature caused by MCS from curvature caused by space-charge effects, so MCS acts as noise in the inference. MCS is a stochastic process, so in theory as the number of tracks increases, the effect of MCS on the learned map should decrease. Therefore, for each detector we train on two sample sizes to test whether MCS noise degrades the measured map when fewer tracks are available.

Both detectors are modeled in Geant4 as active liquid-argon volumes of their dimensions surrounded by a stainless-steel cryostat shell and embedded in an air-filled world volume.

\subsubsection{Surface LArTPC}
\label{sec:g4_sbnd}

For the surface LArTPC, the primary particles are cosmic-ray muons with energies drawn uniformly between 2 and 3~GeV. This is not intended to reproduce the cosmic-ray muon spectrum, which extends to a broader energy range, but instead to provide a test of the model's tolerance to MCS. At this lower energy range, muons experience more MCS while still traversing the entire active volume of the detector.  
The muons are injected from all faces of the active volume, with directions drawn as in Section~\ref{sec:sim_track_grams} to enhance cathode-crossing track statistics and voxel coverage. Only tracks that exit the active volume are retained. Trajectories are recorded with Geant4's default step lengths, which give an average spacing of about 2.5~cm between recorded points. We generate samples of 50,000 and 500,000 tracks, which provide medians of 34 and 344 points per voxel of the reference grid, respectively.

\subsubsection{High-altitude LArTPC}
\label{sec:grams_sim_track_creation}

The primary particles used for the high-altitude LArTPC Geant4 sample study are protons, $\alpha$ particles, and positively and negatively charged muons. These are the particle species in a balloon-altitude flux that are expected to produce track-like trajectories in the TPC. 
The relative abundances and kinetic energy spectra of the four species were generated using EXPACS/PARMA fluxes injected into the GRAMS detector geometry in Geant4, for an altitude of 30~km. For each event we draw a species and energy bin with probability proportional to its rate and then draw the energy log-uniformly within the bin. We limit the step length for charged particles to 1~cm, so that every trajectory is sampled at least once per centimeter. The resulting primary composition is 86.0\% protons, 7.3\% muons ($\mu^+/\mu^-=1.23$), and 6.7\% $\alpha$ particles.

After filtering for through-going tracks, the full sample of 491,745 tracks consists of 81.5\% protons, 7.1\% $\mu^+$, 5.8\% $\mu^-$ and 5.6\% $\alpha$ particles, and covers every voxel of the reference grid with a median of 159 points per voxel. For the statistics test, we also train on the first 50,000 tracks of this sample, which have the same composition and a median of just 16 points per voxel.

\subsection{MicroBooNE Open Dataset Study}
\label{sec:Datasets_ub}

As a challenging extension of the method, we apply our self-supervised distortion-mapping procedure to reconstructed tracks from the MicroBooNE Open Dataset~\cite{Cerati:2023rtv}. In contrast to the previous two controlled studies, this dataset is comprised of simulated neutrino interactions overlaid on real cosmic-ray data. We make use of real cosmic-ray events, but we no longer have access to the underlying undistorted trajectories or a reference distortion map for comparison. Instead, we compare to distortion map measurements provided by the MicroBooNE collaboration. An added complication is that the available track sample in the Open Dataset provides incomplete and highly non-uniform spatial coverage of the detector volume, due to both limited statistics and inactive regions in the detector due to unresponsive readout channels. In addition, reconstructed tracks contain both physical and reconstruction-induced deviations from straightness, including multiple Coulomb scattering, delta rays, and local ambiguities in the three-dimensional reconstruction. The MicroBooNE study therefore provides an illustration of the circumstances under which the method can fall short.

\subsubsection{Track Selection and 3D Reconstruction}

The MicroBooNE Open Dataset provides reduced hit information from the three LArTPC wire planes, conventionally denoted $U$, $V$, and $Y$, together with (neutrino interaction) slice- and event-level reconstruction metadata. For our study, we assume the hit information provided by MicroBooNE has not been space-charge corrected. We look for cosmic-ray muon candidates that are through-going or nearly through-going, since their large spatial extent and approximate linearity provide the strongest geometric constraints for the self-supervised objective.

We first restrict the sample to ``cosmic-like'' activity using the provided slice classification score, requiring \texttt{nu\_score} $\leq 0.3$. Because a single cosmic trajectory can be divided among neighboring reconstructed slices, nearby slice fragments with overlapping time-tick ranges are merged before track selection. Candidate line-like segments are then identified independently in each of the three wire planes using iterative RANSAC fits in $(\mathrm{wire},\mathrm{tick})$ space~\cite{10.1145/358669.358692}. To preferentially select long, well-reconstructed trajectories, candidate segments are required to span at least 4000 ticks (about 86\% of a full drift) and to have a tick coverage of at least 0.67, where the tick coverage is the fraction of 25-tick bins (about 1.4~cm of drift each) between the segment's first and last tick that contain at least one of its hits. This metric helps reject segments that the RANSAC line fit assembled from sparse or disconnected hits. A single segment is selected in each plane, and the resulting $U$, $V$, and $Y$ candidates are required to have mutually compatible drift-time ranges so that they are consistent with projections of the same physical track.

The matched per-plane hits are subsequently converted into three-dimensional spacepoints using an algorithm similar to \texttt{SpacePointSolver}~\cite{DUNE:2020ypp} that utilizes the known MicroBooNE wire-plane geometry and hit timing. Time-compatible combinations of $U$, $V$, and $Y$ hits are used to infer the $(y,z)$ position from wire intersections, while the tick coordinate is converted to the drift coordinate $x$ using the electron drift velocity. Candidate combinations are retained only when the $(y,z)$ positions inferred from the independent wire-pair intersections agree within 10~cm. This procedure yields a total of 49,211 reconstructed three-dimensional through-going track candidates. 

\begin{figure}[htbp]
    \centering
    \includegraphics[width=0.6\textwidth]{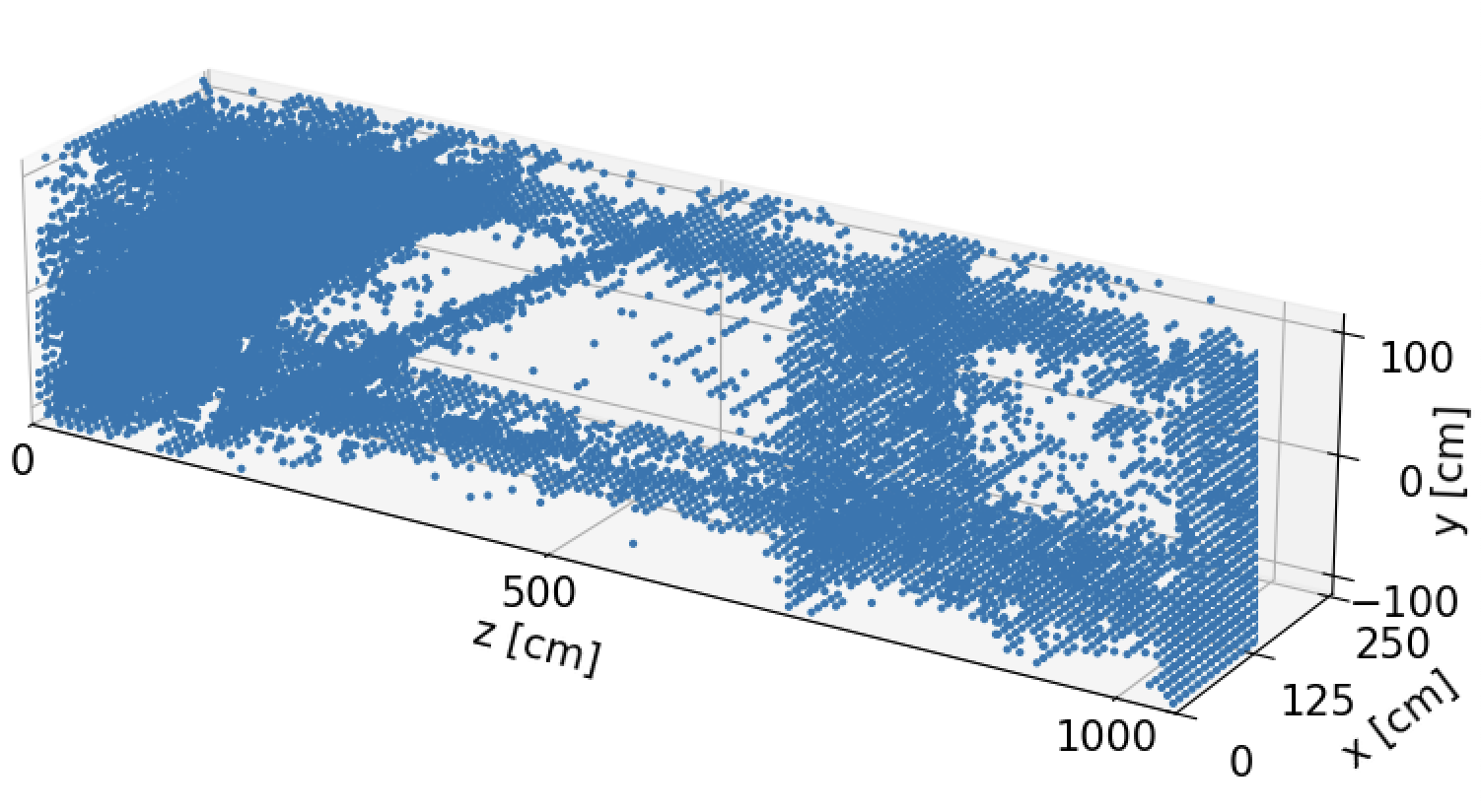}
    \caption{Spatial distribution of empty voxels in the MicroBooNE active volume. Blue points indicate ($10~\mathrm{cm}$)$^3$ voxels containing no reconstructed spacepoints from the selected through-going cosmic-ray track sample, illustrating the incomplete and non-uniform spatial coverage available for self-supervised distortion inference.}
    \label{fig:voxel_coverage}
\end{figure}

An important distinction from the simulation studies is that this track sample does not uniformly cover the MicroBooNE active volume. To quantify the spatial coverage provided by the dataset, we voxelize the detector using ($10~\mathrm{cm}$)$^3$ bins (the same size as used in Ref.~\cite{MicroBooNE:2020kca}), corresponding to a grid of $(N_x,N_y,N_z)=(26,23,105),$ or 62,790, voxels in total. Of these, only 46,619 contain at least one reconstructed spacepoint, corresponding to 74.2\% spatial coverage. Figure~\ref{fig:voxel_coverage} shows the spatial distribution of empty voxels, which are concentrated primarily toward the detector boundaries and known inactive detector regions.

A second major challenge is that the reconstructed MicroBooNE track candidates frequently contain deviations from a single clean trajectory that are unrelated to the space-charge distortion. In addition to MCS, the reconstructed spacepoint clouds can contain localized branching associated with energetic delta rays and reconstruction ambiguities. These effects also violate the approximate-straightness assumption used to construct the geometric baseline and self-supervised training objective.

The MicroBooNE study therefore differs from the preceding applications in two important respects: the track sample provides only sparse and non-uniform spatial support, and the observed trajectories contain significant non-space-charge structure. These features make this study a useful stress test of the conditions under which track geometry alone provides sufficient information for self-supervised distortion mapping. We compare the learned map qualitatively with the drift-direction distortions reported by MicroBooNE~\cite{MicroBooNE:2020kca}.

\section{Results and Network Performance}
\label{sec:Results}

We show the results of our self-supervised method in the different applications laid out in Section~\ref{sec:Datasets}. Section~\ref{sec:res_simple} covers the simplified tracks study, establishing baseline reconstruction performance under idealized conditions. Section~\ref{sec:res_g4} presents a more realistic application of the method with Geant4-generated particle trajectories. Finally, Section~\ref{sec:res_uboone} shows the MicroBooNE Open Dataset study as an application to a large detector with incomplete spatial coverage and reconstruction ambiguities. Note that $\dtrue$ and $\dpred$, the reference and learned drift-direction displacements, correspond to $\Delta x$ in the surface LArTPC and $\Delta z$ in the high-altitude LArTPC (Table~\ref{tab:detectors}). The metrics are those defined in Section~\ref{sec:training_eval}.

Each configuration is trained with three random seeds. The tables give the mean, with the standard deviation over seeds as the uncertainty in the last digits. Each table also lists the baseline from Section~\ref{sec:baseline}. Lastly, note that the reference maps differ in scale. The RMS of $\dtrue$ over the grid is 0.363~cm in the surface LArTPC and 0.18~cm in the high-altitude LArTPC. So, when comparing between detectors, median percent error is the more useful metric.

\subsection{Simplified Tracks}
\label{sec:res_simple}

\begin{figure}[htbp]
    \centering

    \begin{minipage}[t]{0.3\textwidth}
        \centering
        \includegraphics[width=\textwidth]{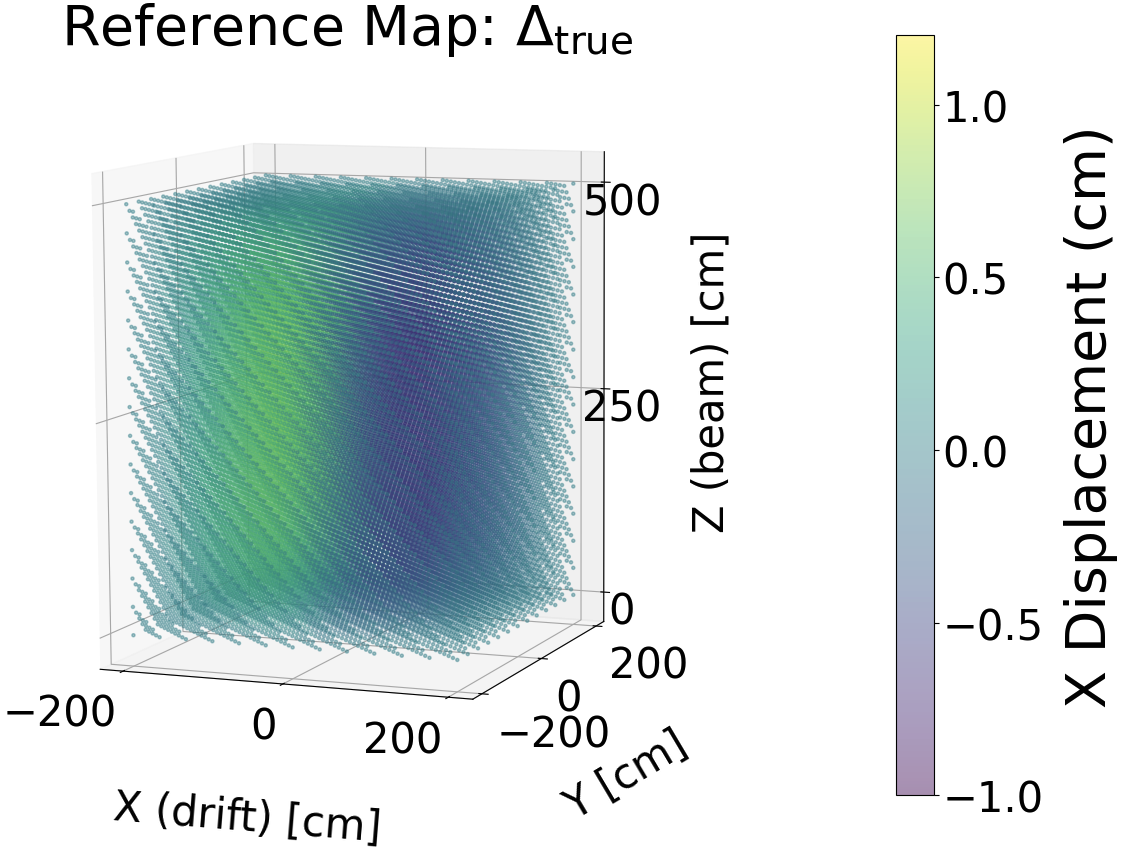}
        \vspace{2mm}
        \small (a)
    \end{minipage}
    \hfill
    \begin{minipage}[t]{0.3\textwidth}
        \centering
        \includegraphics[width=\textwidth]{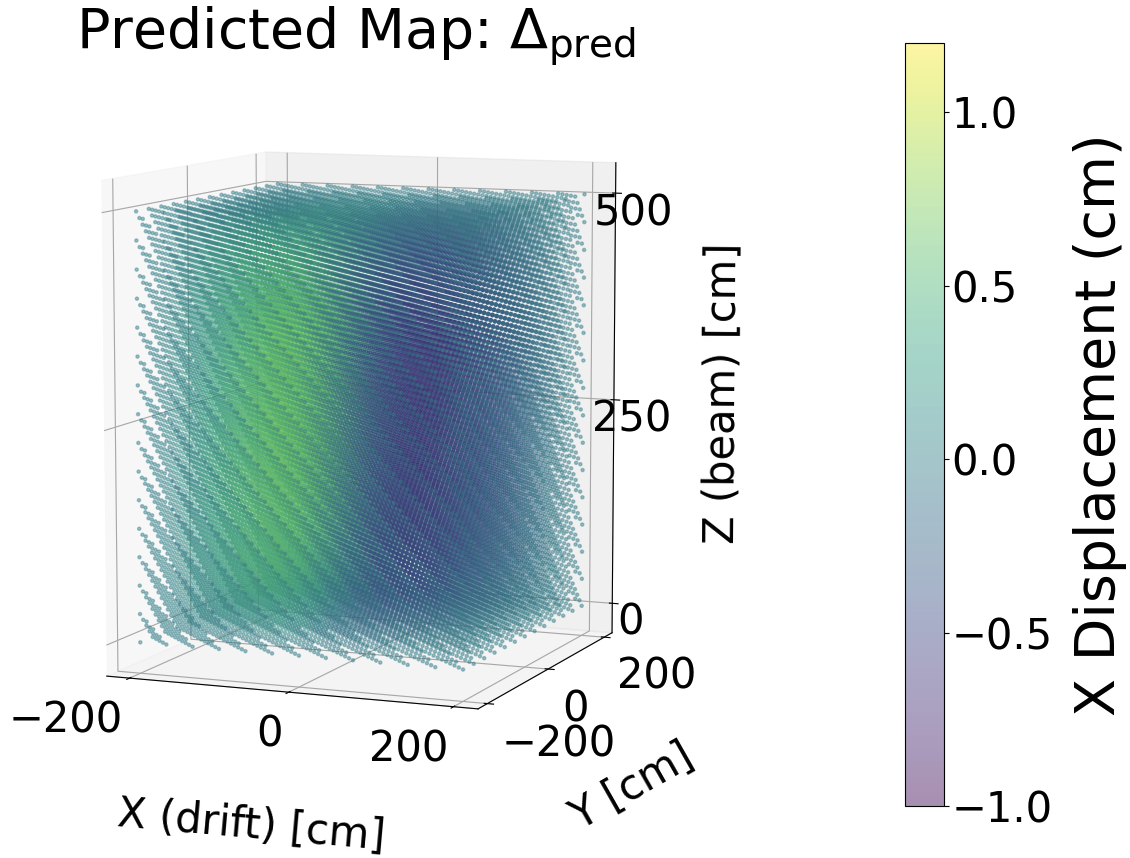}
        \vspace{2mm}
        \small (b)
    \end{minipage}
    \hfill
    \begin{minipage}[t]{0.3\textwidth}
        \centering
        \includegraphics[width=\textwidth]{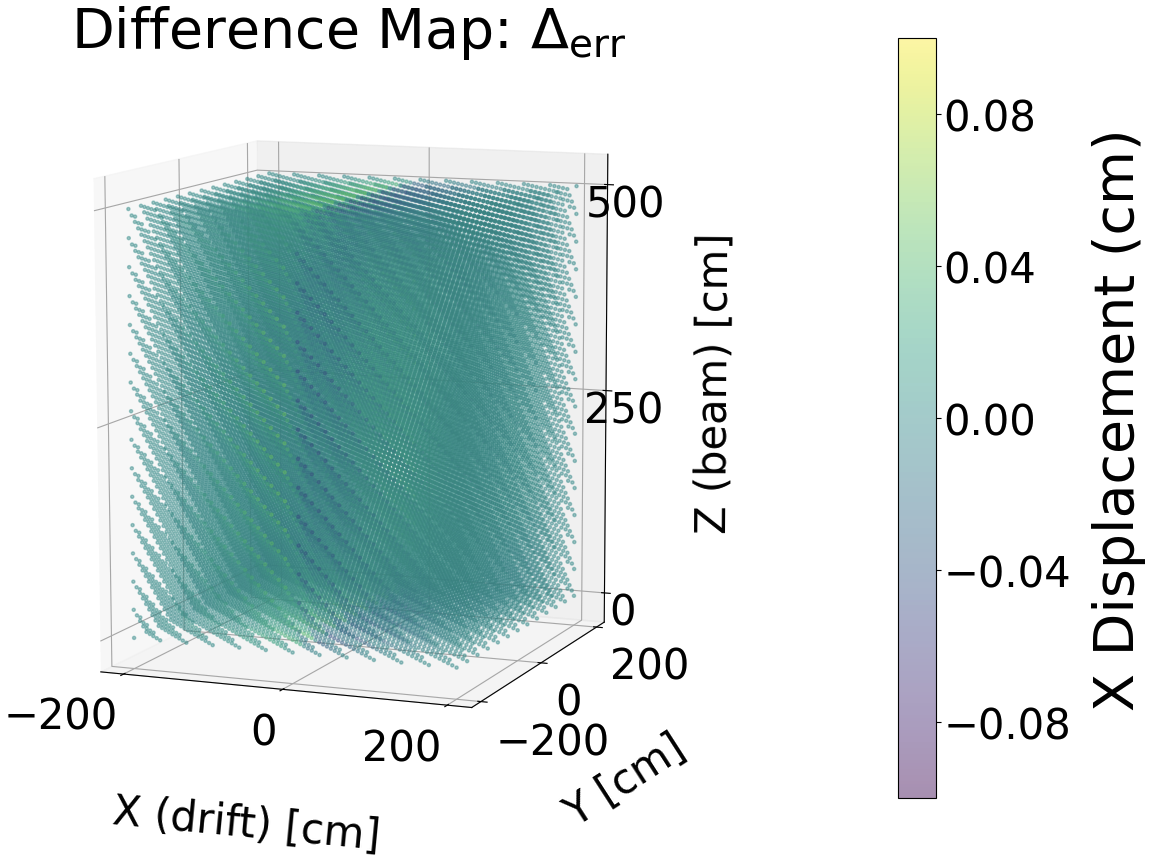}
        \vspace{2mm}
        \small (c)
    \end{minipage}

    \vspace{4mm}

    \begin{minipage}[t]{0.3\textwidth}
        \centering
        \includegraphics[width=\textwidth]{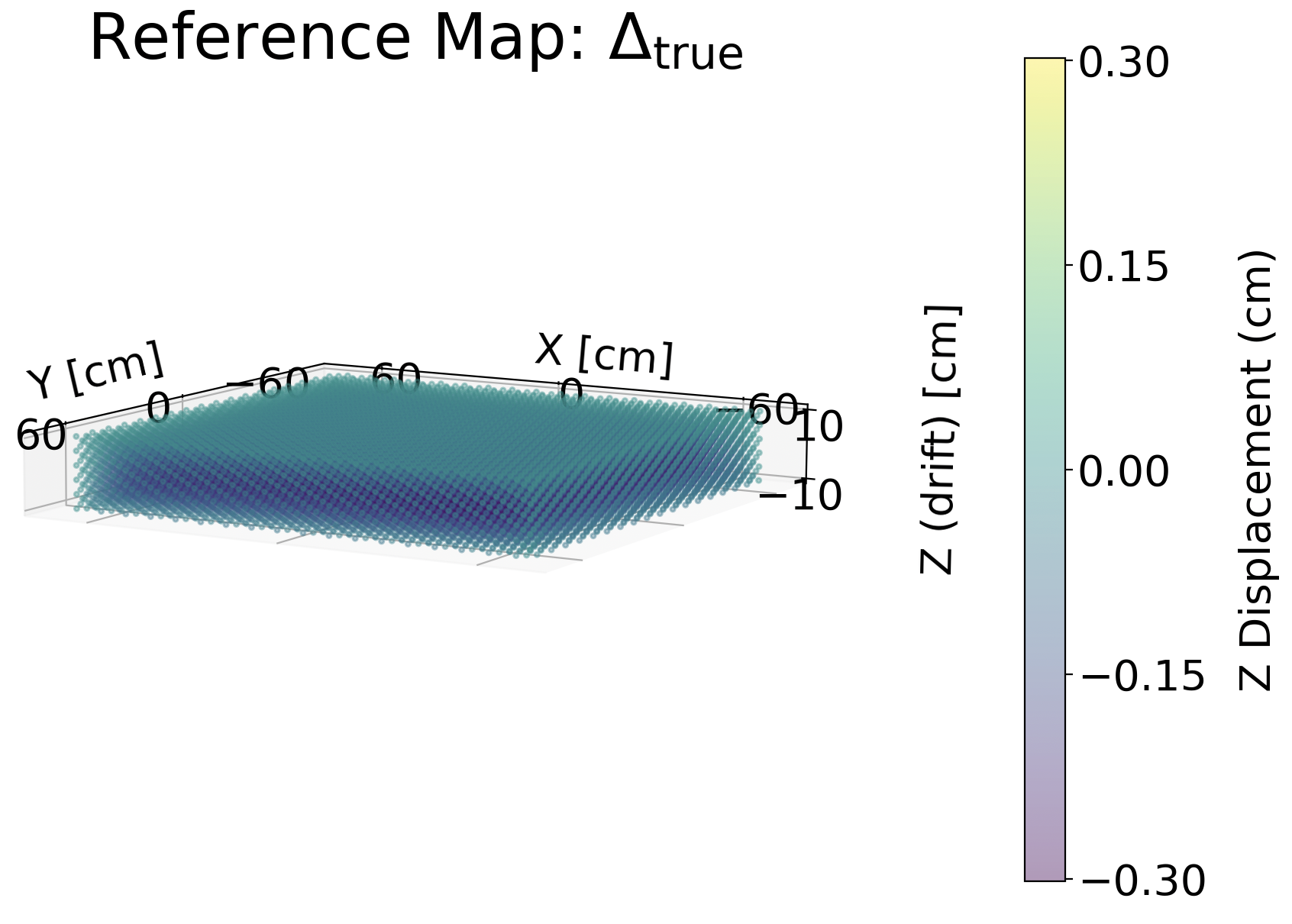}
        \vspace{2mm}
        \small (d)
    \end{minipage}
    \hfill
    \begin{minipage}[t]{0.3\textwidth}
        \centering
        \includegraphics[width=\textwidth]{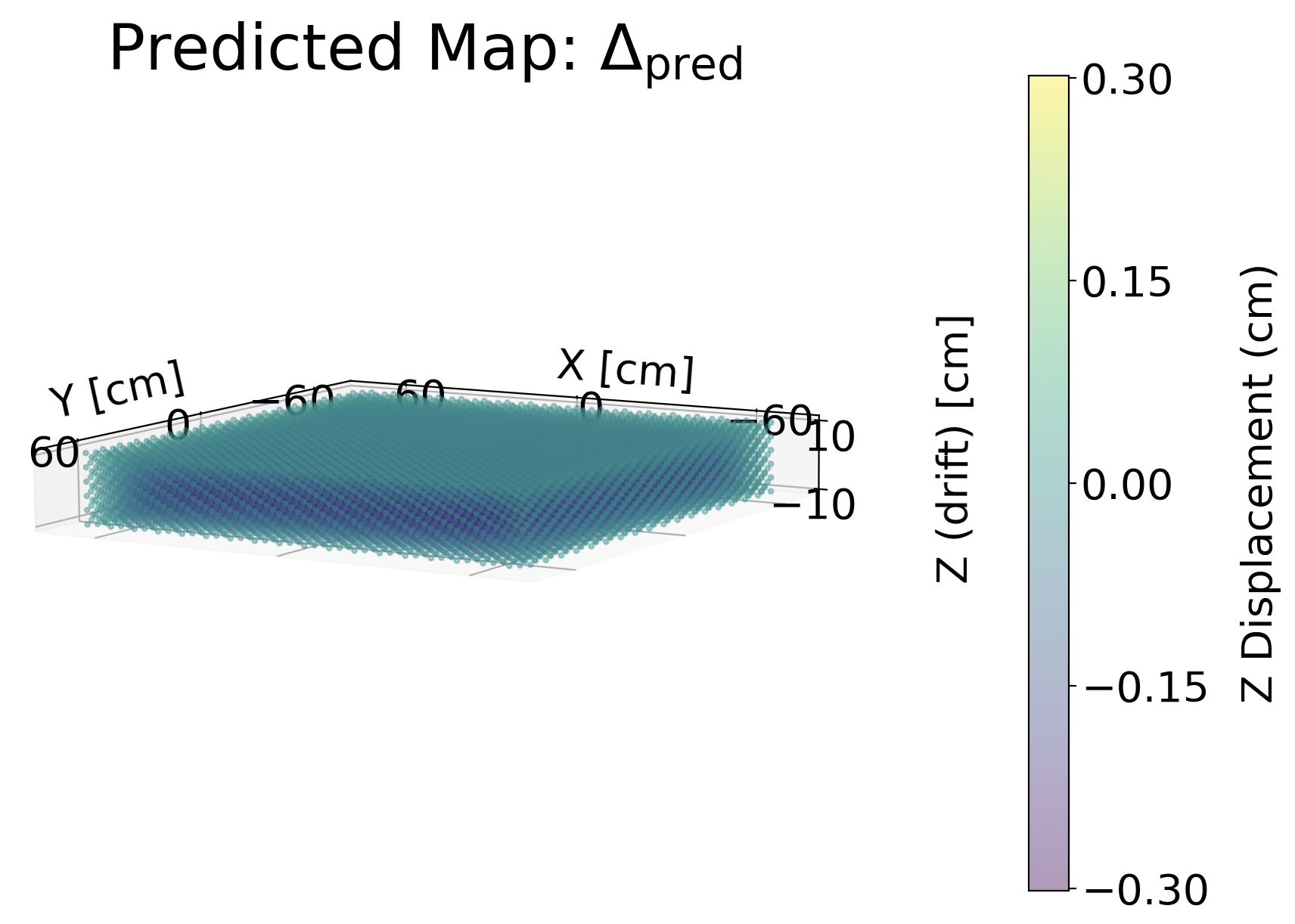}
        \vspace{2mm}
        \small (e)
    \end{minipage}
    \hfill
    \begin{minipage}[t]{0.3\textwidth}
        \centering
        \includegraphics[width=\textwidth]{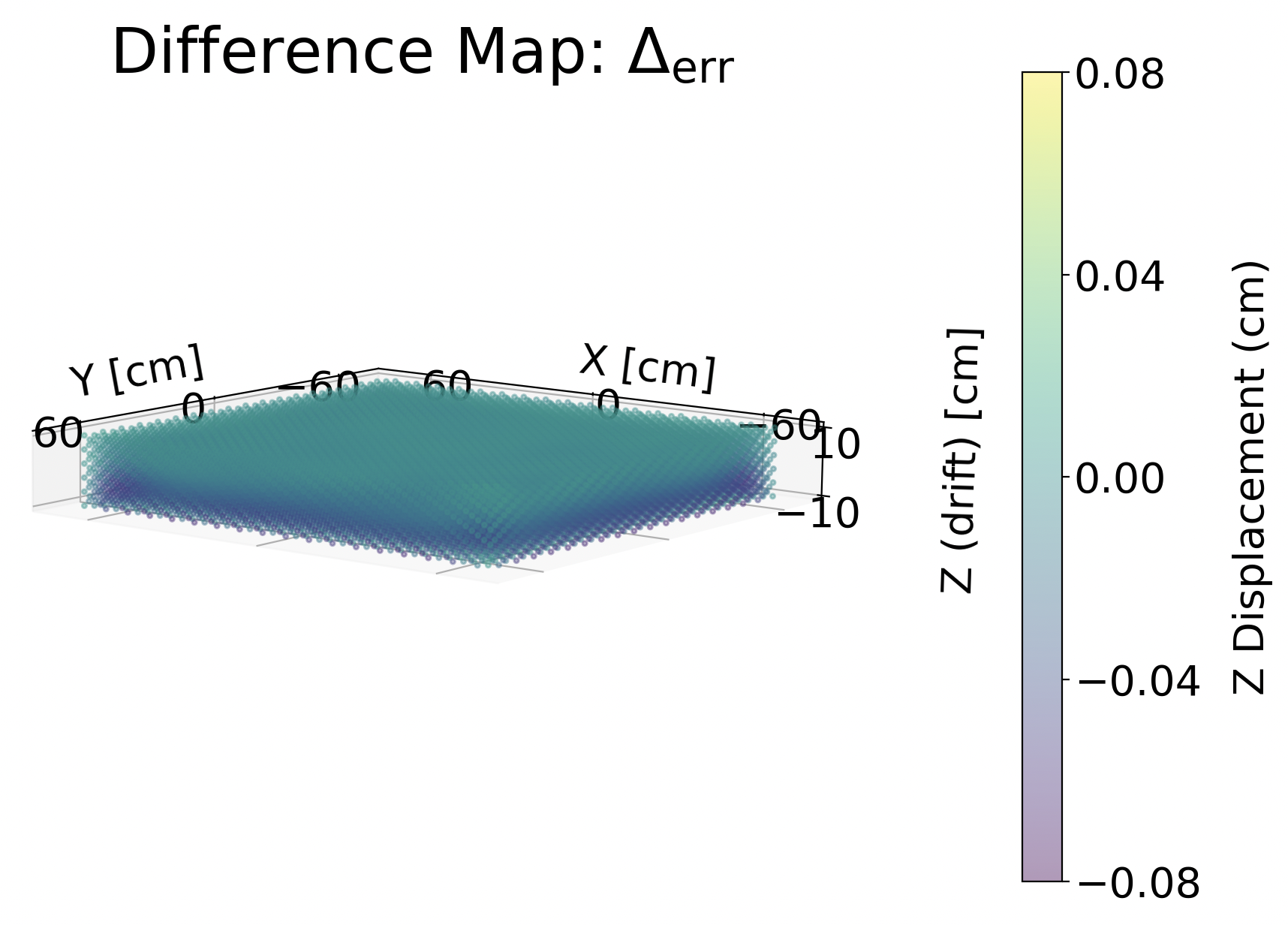}
        \vspace{2mm}
        \small (f)
    \end{minipage}
    
    \caption{Reconstruction from simplified tracks at nominal amplitude. Left: the reference map $\dtrue$, middle: the learned map $\dpred$, right: the difference $\derr$. Top: Surface LArTPC. Bottom: High-altitude LArTPC. The color scale gives the drift-direction displacement in cm.}
    \label{fig:res_simple_3d}
\end{figure}

Table~\ref{tab:res_simple} provides a summary of the simplified straight-line tracks for the standard and scaled distortion maps. Figure~\ref{fig:res_simple_3d} compares the standard reference and learned maps.

\begin{table}[t]
  \centering
  \caption{Reconstruction from simplified straight-line tracks. Network values are the average over three seeds, with the seed-to-seed standard deviation in parentheses. Large-distortion rows use the reference map scaled by 20 and 5.3.}
  \label{tab:res_simple}
  \small
  \begin{tabular}{llccccc}
    \toprule
    Detector & Map / estimate & RMSE & Median & 95th pct. & $s$ & $r$ \\
             &                & [cm] & error [\%] & $|\derr|$ [cm] & & \\
    \midrule
    Surface LArTPC & standard, baseline  & 0.0485      & 10.4    & 0.109              & 0.954     & 0.995 \\
              & standard, network   & 0.013(3)  & 2.3(9)  & 0.029(8)   & 1.002(3)  & 0.9993(6) \\
              & $\times20$, baseline & 1.1387  & 12.32    & 2.4283     & 0.944      & 0.991 \\
              & $\times20$, network & 0.15(1)  & 1.05(3)  & 0.32(4)    & 1.004(2)     & 1.000\textsuperscript{a}  \\
    \midrule
    High-altitude LArTPC & standard, baseline   & 0.0326 & 15.89    & 0.0546               & 0.853      & 0.977 \\
              & standard, network   & 0.0161(4)   & 4.9(4)  & 0.0366(2) & 0.946(2)  & 0.992\textsuperscript{a} \\
              & $\times5.3$, baseline    &  0.1969   & 17.89    & 0.4274 & 0.852      & 0.953 \\
              & $\times5.3$, network & 0.089(1) & 4.2(5)  & 0.204(7)   & 0.947(1)     & 0.991\textsuperscript{a} \\
    \bottomrule
  \end{tabular}\\[2pt]
  {\footnotesize \textsuperscript{a}Seed-to-seed spread below 0.001.}
\end{table}

In the surface LArTPC volume the network reproduces the reference map to an RMSE of 0.013~cm (2-3\% median percent error) and the scale and correlation metrics are both near 1. Notably the baseline predicts the shape correctly ($r =$ 0.995) but is 5\% low in amplitude and noisier from voxel to voxel. The residual map (Figure~\ref{fig:res_simple_3d}, top right) is small throughout the volume and is strongest at the central cathode.

In the high-altitude LArTPC volume the network achieves an RMSE of 0.0161~cm (4-5\% median percent error). The shape is once again well reproduced with $r =$ 0.992, however the amplitude accuracy is noticeably lower than in the surface LArTPC, with $s =$ 0.946. The remaining error is concentrated near the side walls by the cathode. The likely cause for this is that unlike the surface LArTPC map, the high-altitude LArTPC reference does not vanish at the side walls. Instead, it peaks at around $-$0.06~cm there. But the boundary condition of Section~\ref{sec:objective} pins the learned map to zero at the side walls and therefore underestimates the distortion here. This is an expected bias of the boundary condition and is discussed in Section~\ref{sec:discussion}.

The scaled maps reach peak displacements of 15.5~cm (surface LArTPC) and 1.6~cm (high-altitude LArTPC). The network reaches RMSE values of 0.15~cm and 0.089~cm on the surface LArTPC and high-altitude LArTPC volumes respectively, with median percent errors of 1.1\% and 4.2\%, comparable to those in the unscaled case. The $s$ and $r$ values also follow similar trends to their unscaled counterparts, as the $r$ values are near 1 across the board while the scale for the high-altitude LArTPC is significantly lower than that of the surface LArTPC. These results imply the model is distortion scale agnostic.

\subsection{Geant4 Tracks}
\label{sec:res_g4}

\begin{figure}[htbp]
    \centering

    \begin{minipage}[t]{0.48\textwidth}
        \centering
        \includegraphics[width=\textwidth]{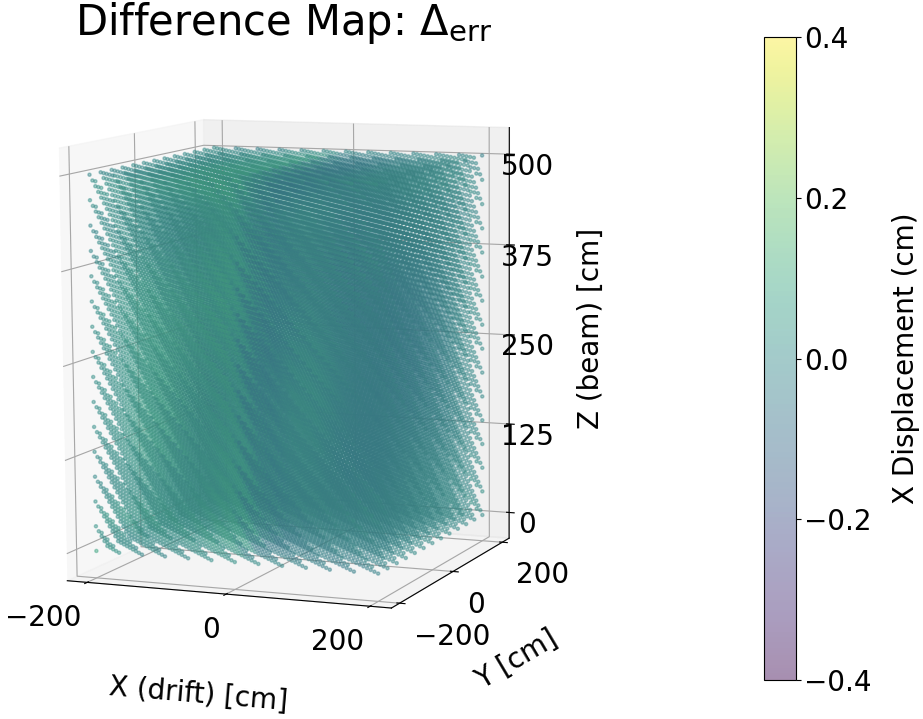}
        \vspace{2mm}
        \small (a)
    \end{minipage}
    \hfill
    \begin{minipage}[t]{0.48\textwidth}
        \centering
        \includegraphics[width=\textwidth]{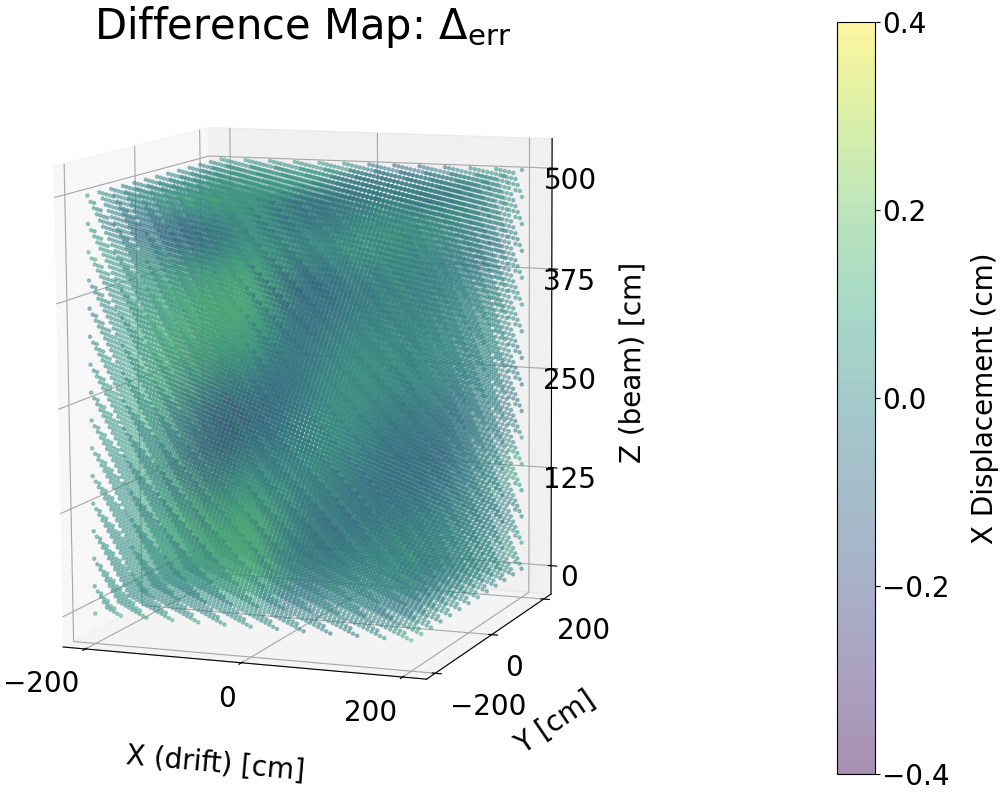}
        \vspace{2mm}
        \small (b)
    \end{minipage}

    \vspace{4mm}

    \begin{minipage}[t]{0.48\textwidth}
        \centering
        \includegraphics[width=\textwidth]{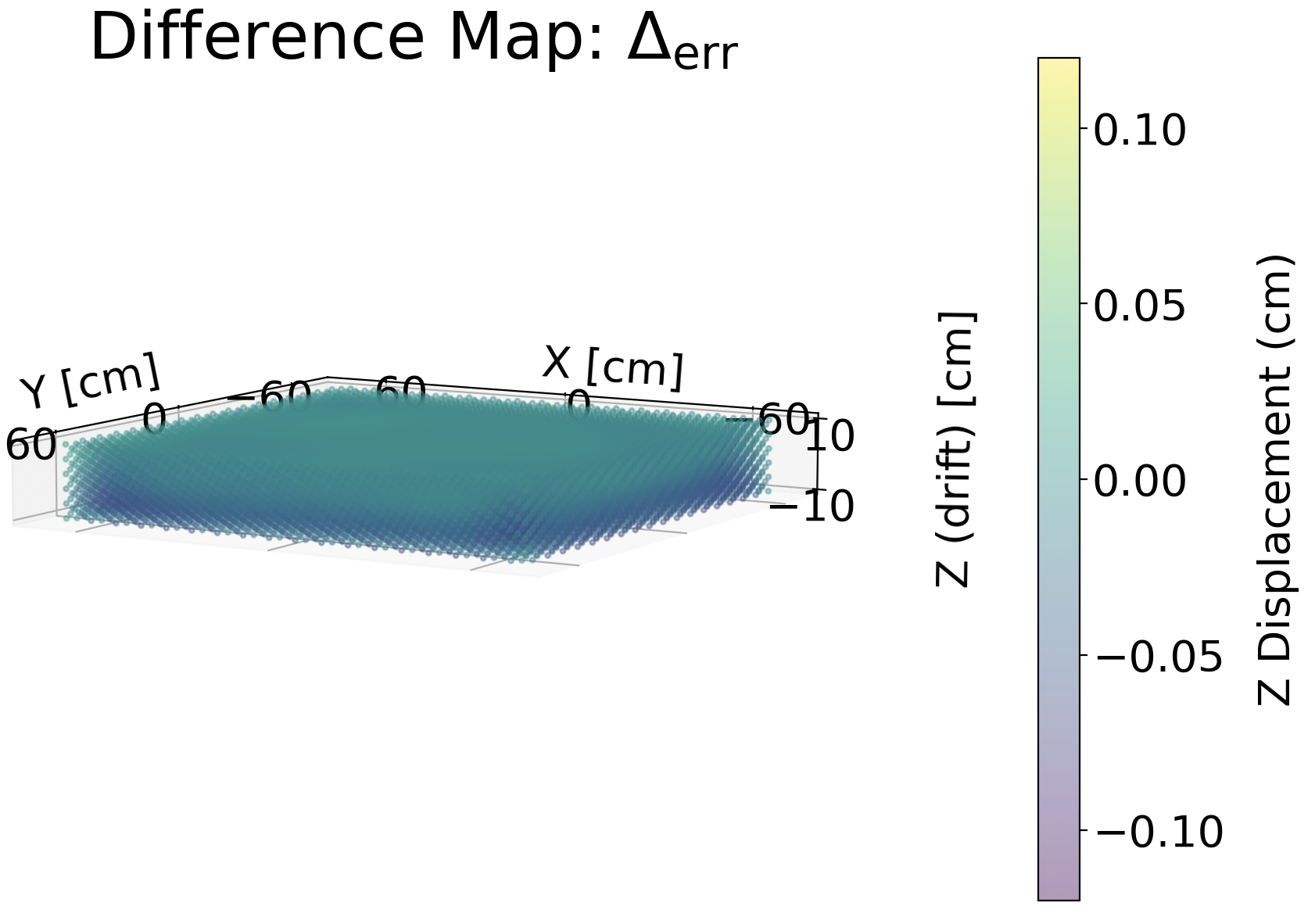}
        \vspace{2mm}
        \small (c)
    \end{minipage}
    \hfill
    \begin{minipage}[t]{0.48\textwidth}
        \centering
        \includegraphics[width=\textwidth]{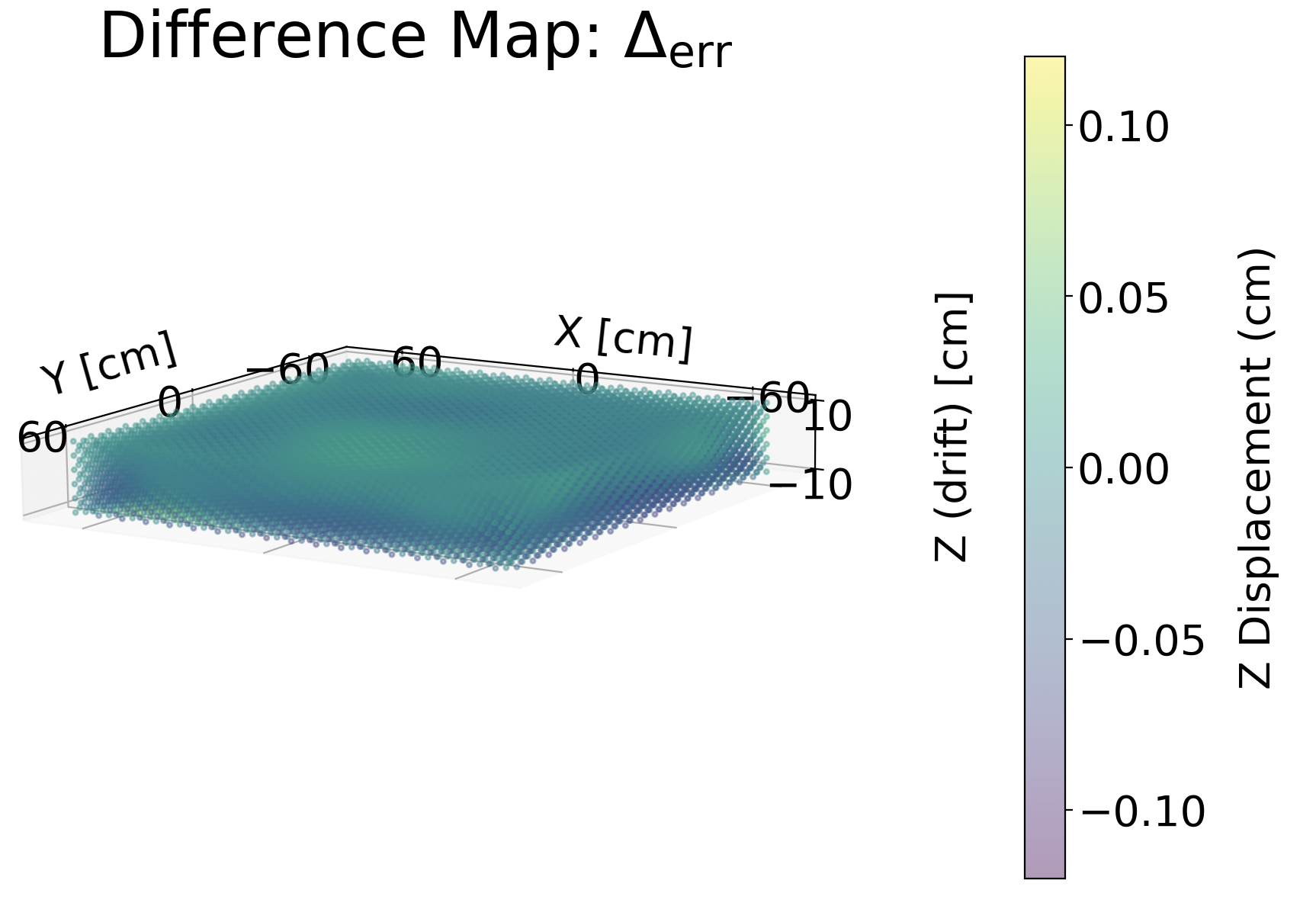}
        \vspace{2mm}
        \small (d)
    \end{minipage}

    \caption{Differences between ground truth and predicted maps, $\derr$, from Geant4 tracks. Top left: 500,000 tracks in the surface LArTPC. Top right: 50,000 tracks in the surface LArTPC. Bottom left: 500,000 tracks in the high-altitude LArTPC. Bottom right: 50,000 tracks in the high-altitude LArTPC. The reference maps are shown in Figure~\ref{fig:res_simple_3d}.}
    \label{fig:res_g4}
\end{figure}

Table~\ref{tab:res_g4} compares the full Geant4 samples, 500,000 tracks per detector, with 50,000-track subsets. The median number of points per voxel is 344 and 34 for the surface LArTPC, and 159 and 16 for the high-altitude LArTPC. The smaller samples are trained for the same number of optimizer steps as the full ones, so that the comparison isolates the amount of data. The learned maps are shown in Figure~\ref{fig:res_g4}.

The models are tested with several different smoothness lengths (selected as described in Section~\ref{sec:training_eval}). We find $\ell =$ 5~cm is best by held out loss for the surface LArTPC and $\ell =$ 2~cm is best for the high-altitude LArTPC. 

\begin{table}[t]
  \centering
  \caption{Reconstruction from Geant4 tracks at standard amplitude for the full samples and $50{,}000$-track subsets ($\ell =$ 5~cm for the surface LArTPC, 2~cm for the high-altitude LArTPC). Network values are the average over three seeds with the standard deviation in parentheses.}
  \label{tab:res_g4}
  \small
  \begin{tabular}{lllccccc}
    \toprule
    Detector & Tracks & Estimate & RMSE & Median & 95th pct. & $s$ & $r$ \\
             &        &          & [cm] & error [\%] & $|\derr|$ [cm] & & \\
    \midrule
    Surface LArTPC & $500{,}000$ & baseline     & 0.0543     & 12.6     & 0.113    & 0.980     & 0.989 \\
              &                 & network & 0.038(4)   & 9.7(1.3) & 0.072(7) & 0.93(1) & 0.996(1) \\
              & $50{,}000$ & baseline     & 0.155      & 31.0     & 0.334    & 0.997     & 0.919 \\
              &                 & network & 0.062(6)     & 14(2)       & 0.15(3)     & 0.95(1)     & 0.983(4)  \\
    \midrule
    High-altitude LArTPC & $500{,}000$ & baseline     & 0.0399       & 20.32         & 0.0710     & 0.834      & 0.947 \\
              &                 & network & 0.0211(5) & 8.4(3)& 0.044(1) & 0.955(4)   & 0.984(1) \\
              & $50{,}000$ & baseline     & 0.0485  & 24.02  & 0.0920  & 0.797      & 0.915 \\
              &                 & network & 0.031(1)       & 13.8(8)     & 0.063(2)     & 0.91(2)      & 0.961(3) \\
    \bottomrule
  \end{tabular}
\end{table}

With the full samples the network reproduces the reference maps with $\sim$ 8--10\% error. The RMSE values are 0.038~cm (surface LArTPC) and 0.021~cm (high-altitude LArTPC). We observe that in both detectors and for both sample sizes, the networks improves the RMSE, median percent error and correlation coefficient $r$. However, the networks effect on the scale coefficient $s$ varies. In the surface LArTPC, $s$ decreases from 0.98 to 0.93, as the smoothness term trades a few percent of amplitude for a large reduction in voxel-level noise. In the high-altitude LArTPC, $s$ improves from 0.834 to 0.955. We expect this is because the cathode distortion is larger in the high-altitude LArTPC. The baseline estimate of zero distortion there produces a worse approximation that is corrected by the network incorporating the measured displacement average at the cathode (\ref{sec:objective}).

For the 50,000 track subset, the baseline becomes much noisier ($r =$ 0.92 in the surface LArTPC, against 0.99 with the full sample). The RMSE and median percent error worsen to $\sim$1.5$\times$ their full sample values for the surface LArTPC and high-altitude LArTPC volumes. There is also a decrease in the correlation coefficient for both configurations. This tells us that the network is dependent on track count and number of points per voxel, though the decline is smaller than the $\sqrt{10}$ expected for a statistics-limited estimate. This is discussed further in Section~\ref{sec:disc_properties}.

\subsection{MicroBooNE Open Dataset Study}

\label{sec:res_uboone}

Lastly, we apply the self-supervised method to the reconstructed MicroBooNE Open Dataset sample described in Section~\ref{sec:Datasets_ub}, and qualitatively compare our result with the published maps from MicroBooNE~\cite{MicroBooNE:2020kca}, which provide cross sections of the SCE distortion at $Z =$ 518 and 995~cm. The MicroBooNE-published distortion tends to be largest toward the center of the detector, with maximum drift-direction distortion size of 4.5~cm, and becomes progressively smaller radially out from the center.  

\begin{figure}[t]
  \centering
  \includegraphics[width=\textwidth]{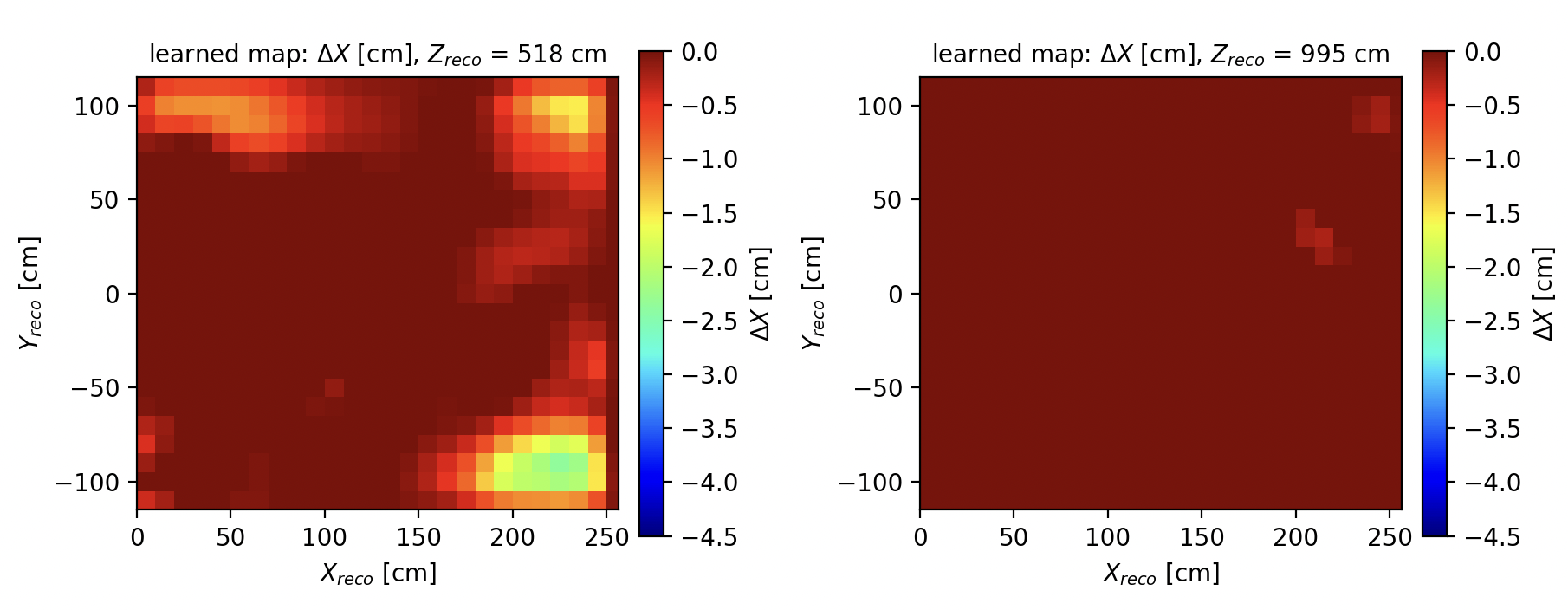}
  \caption{Learned MicroBooNE correction $\Delta X$ in reconstructed coordinates at $Z = 518$\,cm (left) and $Z = 995$\,cm (right). The anode is at $X = 0$ and the cathode at $X = 256$\,cm.}
  \label{fig:res_uboone}
\end{figure}

For our study, at $Z =$ 518~cm, the learned distortion is concentrated near the top and bottom of the detector, while distortion at the center of the slice stays near zero. At $Z =$ 995~cm the learned distortion map is essentially zero everywhere. Neither is consistent with the patterns seen in the MicroBooNE-reported distortion maps.

This result is not unexpected. As discussed in Section~\ref{sec:Datasets_ub}, 26\% of the voxels in the detector volume contain no track points, and the region from $Z=$ 400~cm to 600~cm was particularly empty. With no track signals in these regions, reconstruction artifacts and MCS noise may have a more adverse effect than they do in the idealized Geant4 simulation studies.

\section{Discussion}
\label{sec:discussion}

The primary aim of this work is to develop a method that is able to reconstruct the drift-direction space-charge displacement map with access only to observed (distorted) track data and physics-based assumptions. In a Geant4-based study, the self-supervised method achieves this goal. With 500,000 tracks, the learned maps agree with the reference to a RMSE of 0.38~mm in the surface LArTPC and 0.21~mm in the high-altitude LArTPC. The median percent errors are 10\% and 8\%. Without MCS, the median percent errors drop to 2\% and 5\%. In the surface LArTPC the residual is well below the 3\,mm readout segmentation. The relative accuracy does not change significantly when the distortion is made 20 times (surface LArTPC) or 5.3 times (high-altitude LArTPC) larger, and the accuracy  degrades only slightly with an order of magnitude fewer tracks. 

The model is generally stronger at recovering the shape of the map, than the overall amplitude. All configurations give $r \geq$ 0.98 with the full-statistics Geant4 samples, whereas the inferred amplitudes are 5-7\% low. When applied to the MicroBooNE Open Dataset, the model fails to reconstruct a map that qualitatively agrees with the one published by MicroBooNE. 

The remainder of the discussion first focuses on the properties of the model that lead to these features, in Section~\ref{sec:disc_properties}, and then turns to the contexts in which the method is most applicable, as well as the method's limits when applied to some real datasets, in Section~\ref{sec:disc_al}. Finally, we touch on comparisons to existing calibration methods Section~\ref{sec:dist_comp}.

\subsection{Properties of the Self-supervised Method}
\label{sec:disc_properties}

The baseline provides an initial estimate based on straightness and boundary constraints, but each voxel's information is isolated. The full neural network is able to improve significantly on the baseline by sharing information between voxels through the curvature penalty. This enables the model to consistently reproduce the smooth shape of the distortion maps. This is most clearly seen in the smaller track samples. With 50,000 Geant4 tracks the baseline reaches only $r =$ 0.92 in both detectors, while the network reaches 0.98 in the surface LArTPC and 0.96 in the high-altitude LArTPC. Effectively sharing information also makes the model method more efficient with the amount of input data. With ten times fewer tracks, the network RMSE grows by a factor of 1.5 in both detectors, which is well below the $\sqrt{10} \approx$ 3.2 expected for an estimate limited by statistics.

The method's limitations show up in the scale inaccuracy. We attribute this to two primary effects. The first comes from the curvature penalty flattening peaks in the distortion map. This effect can be seen clearly in the surface LArTPC, where the reference map is close to zero on every face. Despite this, $s$ drops from 1.00 with simplified tracks to 0.93, while the baseline, which has no curvature penalty, stays at $s =$ 0.98. The second effect comes from the condition of zero displacement on the side walls. In the high-altitude LArTPC, the reference map reaches about $-$0.06~cm where the walls meet the cathode. The predicted map is guided towards zero on the walls, and the curvature penalty spreads this error across the volume. However, in tests where this condition was removed, the model performed worse across all metrics, as the map near the walls was less constrained. So the condition is kept despite it limiting the accuracy. Neither of the two effects mentioned change the overall pattern of the map much, which is why $r$ remains high even when $s$ does not.

\subsection{Applications and Limitations}
\label{sec:disc_al}

When considering the best context for applications of the method, the primary requirement is clean tracks that cross the active detector volume from all directions with complete coverage. The method is relatively robust to the input sample statistics, as long as the detector volume is well covered. The cathode-side displacement must be either small or measurable. We use tracks that cross both the anode and cathode, so the precision is limited by how well the distance between the anode and cathode is known. In a compact detector like GRAMS, in the absence of a dedicated SCE calibration hardware system, the self-supervised method, calibrated in scale by a single boundary constraint, could learn the space-charge correction map from cosmic-ray tracks alone during flight. This is likely where the method would be of greatest use.

On the other hand, the method is unable to accurately predict the distortion map for the MicroBooNE Open Dataset. At the two $Z$ slices with a published reference map, the model predicts zero for the majority of each slice. The reason for this may come down to the information available. The track selection only keeps well-reconstructed, long tracks with a large drift-time span. However, this leaves the volume poorly covered (26\% of voxels with no track points), and, in regions where the coverage is low, the model tends toward zero due to the curvature penalty and the boundary conditions. Noise from reconstruction effects and MCS is also more impactful in regions with fewer tracks and also pushes the model towards zero.

Interestingly, the learned MicroBooNE map at $Z=$ 518~cm is largest near the field cage faces. We suspect this could be an effect from transverse direction $(y,z)$ distortions, which published maps in Ref.~\cite{MicroBooNE:2020kca} show are non-zero near the field cage faces. These could shift the track endpoints, which our model would see as a bias in $\Delta x$. This indicates that future applications of the method may benefit from boundary conditions for the transverse components on the field-cage faces as well.

\subsection{Comparison with the MicroBooNE Cosmic-Ray Muon Calibration}
\label{sec:dist_comp}

Aside from not relying on laser calibration data, the self-supervised learning calibration approach we have presented differs from the MicroBooNE calibration approach in how the information in the cosmic-ray tracks is used. Reference~\cite{MicroBooNE:2020kca} first predicts the true entry and exit points of $t_0$-tagged tracks that cross a face of the detector. They then predict the distortion in the bulk using only points where two tracks cross within $1$~cm of each other since their true trajectories must meet there. They take the median of these predictions in each voxel for the final map, and fill in voxels with no pairs using interpolation. In contrast, our method considers the deviation from straightness at each point along the track and lets voxels with few tracks borrow information from their neighbors through the smoothness term. The methods also differ in the information used at the boundary. Reference~\cite{MicroBooNE:2020kca} measures the displacement perpendicular to the face from the track endpoints. However, it uses SCE simulation maps scaled to the measured displacements to provide the distortion at the cathode and anode faces and the remaining components of the other faces. Our method instead sets the drift-direction displacement to zero at the anode and the side walls. At the cathode, it uses the average displacement measured from tracks that cross both the anode and the cathode.

Since our MicroBooNE results do not qualitatively agree with those published by MicroBooNE, we provide a comparison of performance relative to our study with the surface LArTPC (which is comparable to that of MicroBooNE). On simulation, Ref.~\cite{MicroBooNE:2020kca} uses 200,000 $t_0$-tagged tracks and reports a voxel-level resolution of 0.13~cm and a bias of 0.09~cm in $\Delta x$. With 500,000 Geant4 tracks, our surface LArTPC learned map yields a resolution of 0.025~cm in each drift volume and a bias of 0.029~cm. The peak drift-direction displacement of the MicroBooNE map is $\approx$4.5~cm, whereas ours is 0.78~cm. The MicroBooNE resolution and bias are therefore roughly 3\% and 2\% of their peak drift-direction displacement. Our resolution and bias are about 3\% and 4\% of our peak drift-direction displacement. The resolutions and biases are comparable relative to scale, though the MicroBooNE results have been validated on data with the MicroBooNE UV laser system; ours have not.

\section{Conclusion}
\label{sec:Conclusion}

In this paper, we have introduced a self-supervised track distortion mapping approach that uses physics-motivated, track-level geometric consistency as a training signal to reconstruct the drift-direction space-charge displacement map of a LArTPC from observed tracks alone. The method has been demonstrated to work with simulated particle tracks at sea level (mostly cosmic-ray muons) or at high altitude (mostly cosmic-ray protons), indicating that calibration can be done accurately without dedicated calibration systems or a simulated distortion map. Our approach trains a neural network to use the offsets of observed track points from straight lines between their end points, along with boundary conditions at the anode, cathode and field-cage walls, and a regularizing curvature penalty to predict the distortion map.

The method was tested in two different LArTPC detector applications.  With 500,000 Geant4 cosmic tracks, the learned maps agree with the reference at a median percent error of 10 and 8\% respectively, both with correlations of at least 0.98. The method significantly improved on a naive baseline built from the same tracks in all cases, primarily due to the networks ability to correlate information between voxels. The method proved to be unaffected by changes in distortion size, and when trained on an order of magnitude fewer tracks the accuracy only moderately degraded. The surface LArTPC had comparable voxel-level resolution to that of the existing MicroBooNE cosmic-ray muon simulation-based calibration. The main inaccuracy tends to be in the overall amplitude of the map, found to be 5--7\% low. We believe this error comes primarily from the smoothness penalty and some contributions from the condition of zero displacement at the side walls for the high-altitude LArTPC. It is likely that an external measurement of where tracks cross the side walls, such as the track entering/exiting positions determined by external cosmic-ray tracker detectors often employed with LArTPCs, would remove most of this error.

When applied to MicroBooNE open data, our method is unable to reproduce the published space-charge distortion maps. We have argued that uneven coverage of the detector volume, reconstruction ambiguities and MCS, and even some effects from transverse direction distortions are the primary limitations to the method's accuracy. These effects point out future directions for this approach, namely extending the model to predict distortion in all three dimensions, which could also benefit from a small number of anchored measurements to fix the unconstrained components and the amplitude at the boundaries.

The results of this work show that observed cosmic track information is enough to reconstruct the drift-direction space-charge distortion accurately in shape and to within a few percent in scale. This method offers a novel route to SCE calibration, with strong potential usage cases in compact detectors subject to a high cosmic-ray flux, such as GRAMS.

\section*{Acknowledgments}
This work has been supported by the National Science Foundation under OAC-2209917. We acknowledge the MicroBooNE Collaboration for making publicly available the data sets~\cite{MicroBooNE:2022vou} employed in this work. These data sets consist of simulated neutrino interactions from the Booster Neutrino Beamline overlaid on top of cosmic data collected with the MicroBooNE detector~\cite{MicroBooNE:2016pwy}.  The authors would like to particularly thank G.~Cerati for valuable help with utilizing the MicroBooNE Open Dataset and Mike Mooney for his guidance in simulating the SCE maps.
 
\noindent \textit{AI usage statement:} Claude (Opus 4.7-5.5) was used in the editing of and implementation of methods described in this manuscript, utilizing \texttt{Python} and \texttt{C} code. The authors take full responsibility for all results presented.

\bibliographystyle{Frontiers-Vancouver.bst}
\bibliography{biblio.bib}

\end{document}